\pdfoutput=1
\documentclass[aps,prd,reprint,superscriptaddress,longbibliography,nofootinbib]{revtex4-1}
\usepackage{graphicx}
\usepackage{amsmath}
\usepackage{amssymb}
\usepackage{amsfonts}
\usepackage{dcolumn}
\usepackage{dsfont}
\usepackage{makecell}
\usepackage{latexsym}
\usepackage{rotating}
\usepackage{color}
\usepackage{amssymb}
\usepackage{pifont}
\usepackage{latexsym}
\usepackage{bbm}
\usepackage{subfigure}
\usepackage{float}
\usepackage{epsfig}
\usepackage{psfrag}
\usepackage{natbib, hyperref}
\usepackage{bm}
\usepackage{bbm}
\usepackage{amsthm}
\usepackage[normalem]{ulem}
\usepackage{eucal}
\usepackage{mathrsfs}
\usepackage{url}
\usepackage{braket}
\usepackage{multirow}
\usepackage{ulem}
\usepackage{calligra}
\usepackage[T1]{fontenc}
\usepackage[utf8]{inputenc}
\usepackage{newunicodechar}
\usepackage{marvosym}
\usepackage[absolute]{textpos}
\usepackage[cal=cm]{mathalfa}
\usepackage{soul}
\usepackage{gensymb}

\usepackage{color}

\usepackage{hyperref}
\hypersetup{
colorlinks=true,final=true,
        linkcolor=blue,
        citecolor=blue,
        filecolor=blue,
        urlcolor=blue,
}

\begin{document}
\setlength{\abovedisplayskip}{3pt}
\setlength{\belowdisplayskip}{3pt}

\title{Harmonic signatures of altermagnetic bond order in the planar Hall effect at a topological insulator--altermagnet interface}
\author{Juhi Singh}
\email{juhi$\_$s@ph.iitr.ac.in}

\author{Narayan Mohanta}
\email{narayan.mohanta@ph.iitr.ac.in}

\affiliation{Department of Physics, Indian Institute of Technology Roorkee, Roorkee 247667, India}

\begin{abstract}
We investigate the planar Hall effect at a topological insulator--altermagnet interface within the semiclassical Boltzmann formalism, using a Bi$_2$Se$_3$/RuO$_2$(001) slab as a prototype. The heterostructure is described by a tight-binding slab Hamiltonian with sublattice-dependent interfacial coupling. We show that the combined effect of $B_{2g}$ bond order and broken screw symmetry at the interface yields a finite zero-field offset and additional harmonics absent at a topological insulator--antiferromagnet interface. The parity relation under bond-order reversal determines the allowed harmonics. The antiferromagnetic interface supports harmonics with $n\equiv2\,(\mathrm{mod}\,4)$, whereas the altermagnetic interface allows additional $n\equiv0\,(\mathrm{mod}\,4)$ harmonics that are odd under reversal of the altermagnetic bond order. We also explore the effects of Néel-vector rotation, in-plane field rotation, and sublattice anisotropy on the planar Hall response. Furthermore, we use a minimal model to understand the origin of these responses. Overall, our study identifies the planar Hall effect as a potential probe for detecting altermagnetic bond order at topological insulator interfaces.
\end{abstract}

\maketitle

\section{Introduction}

Altermagnets have emerged as a distinct class of collinear magnetic materials that exhibit momentum-dependent spin splitting yet have zero net magnetization~\cite{Smejkal2022PRX_beyond,Smejkal2022PRX_landscape,Mazin2022}. Unlike conventional ferromagnets and antiferromagnets, their spin-split bands arise from a symmetry relation between oppositely polarized magnetic sublattices and the crystal structure. This unconventional spin symmetry can yield anisotropic electronic structures and transport responses that are absent in conventional magnetic systems~\cite{Hayami2019,Yuan2020,Smejkal2020SciAdv,GonzalezHernandez2021}. Following theoretical predictions of candidate materials, altermagnetic spin splitting has been directly observed by photoemission in MnTe, CrSb, and KV$_2$Se$_2$O~\cite{Krempasky2024,Lee2024,Osumi2024,Reimers2024,Ding2024,Jiang2025}. A spontaneous anomalous Hall effect at zero magnetization has been predicted theoretically~\cite{Smejkal2022NRM,Attias2024,Sheoran2025} and experimentally observed in MnTe, Mn$_5$Si$_3$, and CrSb~\cite{GonzalezBetancourt2023,Reichlova2024,ZhouZ2025}. Altermagnets are also predicted to host spin-splitter currents~\cite{GonzalezHernandez2021} and tunneling magnetoresistance~\cite{Smejkal2022PRX_GMR}, making them promising for spintronics.

Topological insulators (TIs) are insulating in the bulk but host metallic boundary states protected by time-reversal symmetry~\cite{HasanKane2010,QiZhang2011}. Owing to spin--momentum locking, TI surface electrons are highly sensitive to magnetic perturbations~\cite{Hsieh2009}. This sensitivity has motivated extensive work on magnetic TIs~\cite{Tokura2019,Bernevig2022}, leading to the observation of the quantum anomalous Hall effect~\cite{Chang2013,ChangRMP2023} and the discovery of intrinsic antiferromagnetic TIs~\cite{Otrokov2019}. Magnetic proximity provides a versatile route to tune TI surface states via interfacial exchange coupling~\cite{Tokura2019,Bhattacharyya2021}. Ferromagnet--TI and antiferromagnet--TI heterostructures have been widely studied, where proximity-induced exchange gaps can drive transport phenomena such as the anomalous Hall effect and the anisotropic planar Hall effect~\cite{Garate2010,Yokoyama2010,Luo2013,Wei2013,Katmis2016,Mohanta_SciRep2017,Mogi2019,Rakhmilevich2018,Singh2024,Suri2024,Matetskiy2015,He2017,He2018}. Altermagnets offer a distinct form of magnetic proximity by combining compensated magnetic order with spin-split bands~\cite{Sattigeri2023,Ezawa2024}. Theory predicts that altermagnet--TI interfaces can host surface Chern phases and higher-order topological phases~\cite{Jiang2026,Li2024HOTI,Wang2026Floquet,MaJia2024PRB,MaJia2024QF,GonzalezHernandez2025}. Predicted transport responses include anomalous and layer Hall effects~\cite{Chen2025PRL,Qin2026}, as well as interface-controlled spin--charge conversion~\cite{Singh2024arXiv}. Exchange coupling at an altermagnet--TI interface was recently demonstrated in CrSb/(Bi,Sb)$_2$Te$_3$ thin films~\cite{Chen2026CrSb}.

The planar Hall effect (PHE) is a transverse response that arises when an in-plane magnetic field is applied at an angle to the current~\cite{Nandy2017,Burkov2017,He2019,Ghorai2025}. On TI surfaces, it can originate from field-induced anisotropic backscattering~\cite{Taskin2017,Ma2024} and from a tilt of the Dirac cone~\cite{Zheng2020}, while Berry curvature and the orbital magnetic moment provide additional geometric contributions~\cite{Nandy2018,Battilomo2021,Cullen2021,Wang2024PHE}. In altermagnets, momentum-dependent spin splitting leads to nearly half-quantized planar Hall responses~\cite{Korrapati2025,Ezawa2025} and to quantum-geometric signatures in planar magnetotransport~\cite{Ouyang2025,Fang2024,Farajollahpour2025,Yu2025}. At altermagnet--TI interfaces, the proximity-induced altermagnetic exchange field enhances both the linear and nonlinear PHE of the surface states~\cite{Liu2025}. However, beyond enhancement, the role of altermagnetic bond order on the angular dependence and symmetry of the planar Hall response remains unclear. 
In this work, we study the PHE at a Bi$_2$Se$_3$/RuO$_2$(001) interface using a tight-binding slab model with sublattice-resolved interfacial coupling. We treat RuO$_2$ as a prototype of $d$-wave ($B_{2g}$) altermagnetic bond order~\cite{Ahn2019,Smejkal2020SciAdv} and model it using a symmetry-based minimal Hamiltonian~\cite{Roig2024,Fernandes2024}. RuO$_2$ was among the first proposed altermagnets, and neutron scattering reported collinear antiferromagnetic order in RuO$_2$~\cite{Berlijn2017}. In its rutile structure, the two antiparallel Ru sublattices are related by a fourfold screw rotation, rather than by a translation or inversion, leading to a $d$-wave spin splitting~\cite{Smejkal2020SciAdv}. Anomalous Hall and photoemission measurements have been interpreted in terms of altermagnetism~\cite{Feng2022,Fedchenko2024}, whereas muon-spin-rotation and neutron-diffraction studies find no magnetic order in bulk crystals~\cite{Hiraishi2024,Kessler2024}. We therefore use RuO$_2$ as a representative rutile $d$-wave altermagnet; the symmetry analysis below does not depend on the specific material. We compute the planar Hall conductivity within the semiclassical Boltzmann formalism, including Berry-curvature and orbital-magnetic-moment corrections. Considering both N\'eel-vector rotation and in-plane magnetic-field rotation, we find that altermagnetic bond order generates a finite zero-field planar Hall response and additional angular harmonics that are absent at an antiferromagnetic interface. These findings indicate that the PHE could be used to probe altermagnetic bond order at TI interfaces.

\begin{figure}[t]
\begin{center}
\vspace{-0mm}
\epsfig{file=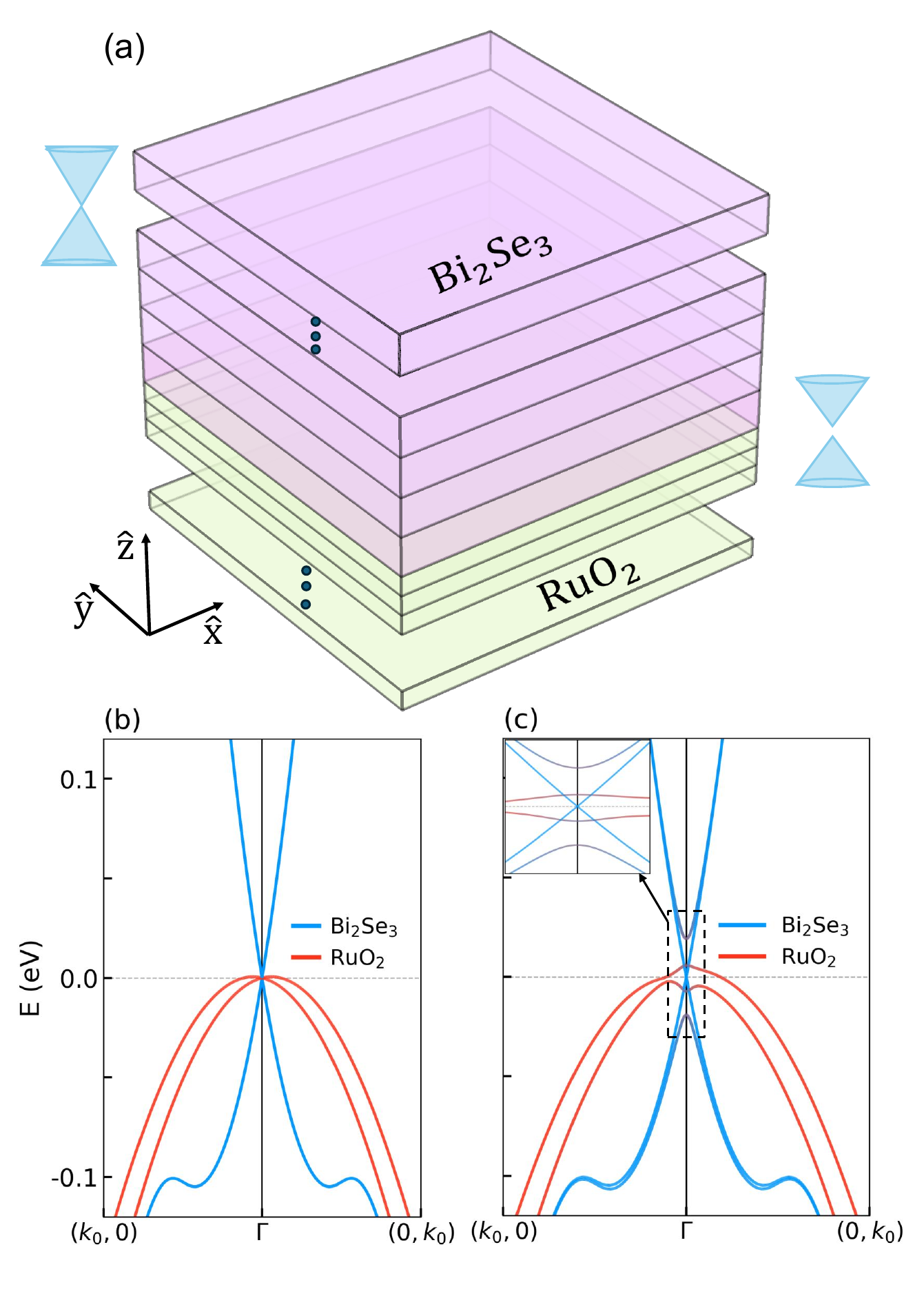,trim=0.2in 0.2in 0.2in 0.2in,clip=false, width=86mm}
\caption{Schematic and electronic band structure of the TI/AM interface.
(a) Bi$_2$Se$_3$/RuO$_2$ slab heterostructure stacked along the $\hat{z}$ direction, consisting of $\mathrm{N_{TI}}$ quintuple layers of the topological insulator Bi$_2$Se$_3$ (pink) interfaced with $\mathrm{N_{AM}}$ layers of the altermagnet RuO$_2$ (green). Low-energy band structure along the path $(k_0,0)$--$\Gamma$--$(0,k_0)$, with $k_0=0.15$~\AA$^{-1}$, for interfacial tunneling amplitudes (b) $t_{a1}=t_{a2}=t_{b1}=t_{b2}=0$ and (c) $t_{a1}=0.03$, $t_{a2}=0.05$, $t_{b1}=0.01$, and $t_{b2}=0.02$~eV. The color of the bands indicates their weight on the Bi$_2$Se$_3$ and RuO$_2$ blocks of the slab. The inset in (c) magnifies the region near $\Gamma$, showing the gap opened at the interfaced Dirac cone. The number of layers is $\mathrm{N_{TI}}=8$ and $\mathrm{N_{AM}}=6$.}
\label{fig1}
\vspace{-4mm}
\end{center}
\end{figure}

\section{Model and method}
\label{sec:model}

We construct the full slab Hamiltonian of the topological insulator-altermagnet (TI/AM) heterostructure formed by $\mathrm{N_{TI}}$ quintuple layers (QLs) of Bi$_2$Se$_3$ stacked on top of $\mathrm{N_{AM}}$ layers of RuO$_2$. The slab is terminated along the tetragonal $c$ axis (the $(001)$ surface), as shown in Fig.~\ref{fig1}(a). Since translational symmetry is preserved within the plane, the in-plane momentum $\mathbf{k}_{\parallel}=(k_x,k_y)$ remains a good quantum number. Along the stacking axis, the system is described in real space using open boundary conditions. Each Bi$_2$Se$_3$ QL provides the basis states $\{\ket{P1^{+}_z\!\uparrow},\ket{P2^{-}_z\!\uparrow},\ket{P1^{+}_z\!\downarrow},\ket{P2^{-}_z\!\downarrow}\}$. Each RuO$_2$ unit cell contributes $\{\ket{A\!\uparrow},\ket{A\!\downarrow},\ket{B\!\uparrow},\ket{B\!\downarrow}\}$, where $A$ and $B$ label the two Ru sublattices. Therefore, the full Hilbert space has dimension $4(\mathrm{N_{TI}}+\mathrm{N_{AM}})$.

In this layer-resolved basis, the Hamiltonian is block tridiagonal,
\begin{equation}
H(\mathbf{k}_{\parallel}) =
\begin{pmatrix}
H_0 & H_1^{\dagger} & & & & & &\\
H_1 & H_0 & \ddots & & & & &\\
 & \ddots & \ddots & H_1^{\dagger} & & & &\\
 & & H_1 & H_0 & H_{\mathrm{T}} & & &\\
 & & & H_{\mathrm{T}}^\dagger & \mathcal{H}_0 & \mathcal{H}_1 & &\\
 & & & & \mathcal{H}_1^\dagger & \mathcal{H}_0 & \mathcal{H}_1 & \\
 & & & & & \mathcal{H}_1^\dagger & \mathcal{H}_0 & \ddots \\
& & & & & & \ddots & \ddots
\end{pmatrix},
\label{eq:Hslab_full}
\end{equation}
Here, the upper-left block represents the Bi$_2$Se$_3$ slab, with intra-QL block $H_0$ and inter-QL hopping $H_1$. The lower-right block represents the RuO$_2$ slab, with intra-layer block $\mathcal{H}_0$ and inter-layer hopping $\mathcal{H}_1$. The matrix $H_{\mathrm{T}}$ describes interfacial tunneling. The explicit forms of $(\mathcal{H}_0,\mathcal{H}_1)$ and $(H_0,H_1)$ are given in Appendix~\ref{appendix:slab_model} and \ref{appendix:TI_slab}, respectively. The interfacial tunneling matrix $H_{\mathrm{T}}(\mathbf{k}_{\parallel})$, which couples the bottommost QL to the topmost RuO$_2$ layer terminated on sublattice $A$, is
\begin{equation}
H_{\mathrm{T}}(\mathbf{k}_{\parallel}) =
\begin{pmatrix}
t_{a1} & 0      & t_{b1} & 0 \\
t_{a2} & 0      & t_{b2} & 0 \\
0      & t_{a1} & 0      & t_{b1} \\
0      & t_{a2} & 0      & t_{b2}
\end{pmatrix}
% \begin{pmatrix}
% t_{a1}~~ & t_{a2}~~ & 0 ~~& 0~~ \\
% 0~~ & 0~~ & t_{a1}~~ & t_{a2}~~ \\
% t_{b1}~~ & t_{b2}~~ & 0 ~~& 0 ~~\\
% 0~~& 0 ~~& t_{b1}~~ & t_{b2}~~
% \end{pmatrix},
\label{eq:T_matrix}
\end{equation}

Here, $t_{a1},t_{a2}$ ($t_{b1},t_{b2}$) denote the spin-preserving tunneling amplitudes from sublattice $A$ ($B$) to the TI orbitals $P1^{+}_{z}$ and $P2^-_z$, respectively. For simplicity, we set all spin-flip tunneling terms to zero. The values of these tunneling matrix elements are set by the interface geometry and orbital character. Because the RuO$_2$(001) surface is $A$ terminated, we naturally have $t_{a1},t_{a2}>t_{b1},t_{b2}$. Also, $t_{a2}>t_{a1}$ and $t_{b2}>t_{b1}$ because $P2^{-}_{z}$ hybridizes more strongly than $P1^{+}_{z}$. This is because it has predominantly Se $p_z$ character and lies closer to the Fermi level~\cite{Liu2010}. Therefore,
\begin{equation}
    t_{a2}>t_{a1}>t_{b2}>t_{b1}.
    \label{eq:hopping}
\end{equation}
First-principles calculations report a proximity-induced gap of $\sim0.054$~eV for Bi$_2$Se$_3$ interfaced with MnSe~\cite{Luo2013}. Since the interfacial tunneling amplitudes for Bi$_2$Se$_3$/RuO$_2$ are not known, we treat them as representative phenomenological parameters and choose $t_{a2}=0.050$~eV. The remaining amplitudes are taken in the order defined by Eq.~\eqref{eq:hopping}: $t_{a1}=0.030$~eV, $t_{b2}=0.020$~eV, and $t_{b1}=0.010$~eV.

Figure \ref{fig1}(b) displays the band structure of the heterostructure with the tunneling matrix set to zero. In this limit, the Dirac bands remain gapless at the $\Gamma$ ($k_x=k_y=0$) point, with AM-like bands appearing in their vicinity. The orbital weight used as a color scale for the bands is defined as, with $\mathcal{N}=4(\mathrm{N_{TI}+N_{AM}})$ the total Hilbert-space dimension,
\[
w_{\mathrm{AM},n}(\mathbf{k}) = \langle\psi_n(\mathbf{k})|\,P_{\mathrm{AM}}\,|\psi_n(\mathbf{k})\rangle
= \sum_{\mu=4\mathrm{N}_{\mathrm{TI}}+1}^{\mathcal{N}} \big|\psi_n^{\mu}(\mathbf{k})\big|^2,
\]
with the TI weight
\[
w_{\mathrm{TI},n}(\mathbf{k}) = 1 - w_{\mathrm{AM},n}(\mathbf{k}).
\]
The corresponding slab projectors,
\[
P_{\mathrm{TI}}=\sum_{\mu=1}^{4\mathrm{N}_{\mathrm{TI}}}|\mu\rangle\langle\mu|,
\qquad
P_{\mathrm{AM}}=\sum_{\mu=4\mathrm{N_{TI}}+1}^{\mathcal{N}}|\mu\rangle\langle\mu|,
\]
satisfy $P_{\mathrm{TI}}+P_{\mathrm{AM}}=\mathbbm{1}$, and the total $\mathcal{N}$-dimensional basis is decomposed as
\[
\{|\mu\rangle\}_{\mu=1}^{\mathcal{N}}
= \underbrace{\{|1\rangle,\dots,|4\mathrm{N_{TI}}\rangle\}}_{\text{TI block}}
\;\cup\;
\underbrace{\{|4\mathrm{N_{TI}}+1\rangle,\dots,|\mathcal{N}\rangle\}}_{\text{AM block}}.
\]
When tunneling is turned on, a gap opens in the Dirac band corresponding to the interfaced surface, while the other Dirac crossing remains gapless. Also, the orbital character of TI and AM transfers at the interface, as shown in Fig. \ref{fig1}(c).

The planar Hall conductivity (PHC) is evaluated within the semiclassical Boltzmann framework with Berry-curvature corrections~\cite{Xiao2010}. %~\cite{Singh2024}.
In the presence of an in-plane magnetic field $\mathbf{B}=B(\cos\varphi_B,\,\sin\varphi_B,\,0)$, the band velocity and the phase-space measure acquire anomalous corrections. The conductivity tensor then reads
\begin{equation}
  \sigma_{ab} = e^{2}\tau_{\mathrm{r}} \sum_{n}\!
  \int\!\frac{d^2k}{(2\pi)^2}\,
  \left(-\frac{\partial f}{\partial\epsilon}\right)
  \mathcal{D}_n(\mathbf{k})\,
  \tilde{v}^{n}_{a}\,\tilde{v}^{n}_{b},
  \label{eq:sigma}
\end{equation}
Here $\tau_{\mathrm{r}}$ is the relaxation time, $\mathcal{D}_n=\big[1+(e/\hbar)\,\mathbf{B}\!\cdot\!\boldsymbol{\Omega}_n\big]^{-1}$ is the phase-space factor, and $\tilde{\mathbf{v}}_n=\mathbf{v}_n+(e/\hbar)(\mathbf{v}_n\!\cdot\!\boldsymbol{\Omega}_n)\mathbf{B}$ is the corrected velocity. The band velocity is $\mathbf{v}_n=\hbar^{-1}\nabla_{\mathbf{k}}\tilde{\epsilon}_n$, where the field-corrected energy is $\tilde{\epsilon}_n=\epsilon_n-\mathbf{m}_n\!\cdot\!\mathbf{B}$ and $\mathbf{m}_n$ is the orbital magnetic moment. At finite field, we include a Zeeman term $(g\mu_B/2)\,\mathbf{B}\hspace{0.1mm}\cdot\hspace{0.1mm}\boldsymbol{\sigma}$ in every layer of the slab. We use $g_{\mathrm{TI}}=20$ for Bi$_2$Se$_3$~\cite{Fu2016} and $g_{\mathrm{AM}}=2$ for RuO$_2$. The in-plane components $\Omega_{x,y}$ and $m_{x,y}$ that contribute to the PHE are finite due to the layered structure of our model (Appendix~\ref{appendix:berry}). Since Eq.~\eqref{eq:sigma} is symmetric under $a\leftrightarrow b$, $\sigma_{xy}$ is the symmetric planar Hall part of the conductivity tensor. We do not consider the antisymmetric anomalous Hall response here. At $B=0$, all field-dependent contributions vanish, and Eq.~\eqref{eq:sigma} reduces to the Drude conductivity of the proximitized bands.

\section{Results}

\begin{figure}[t]
\begin{center}
\vspace{-0mm}
\epsfig{file=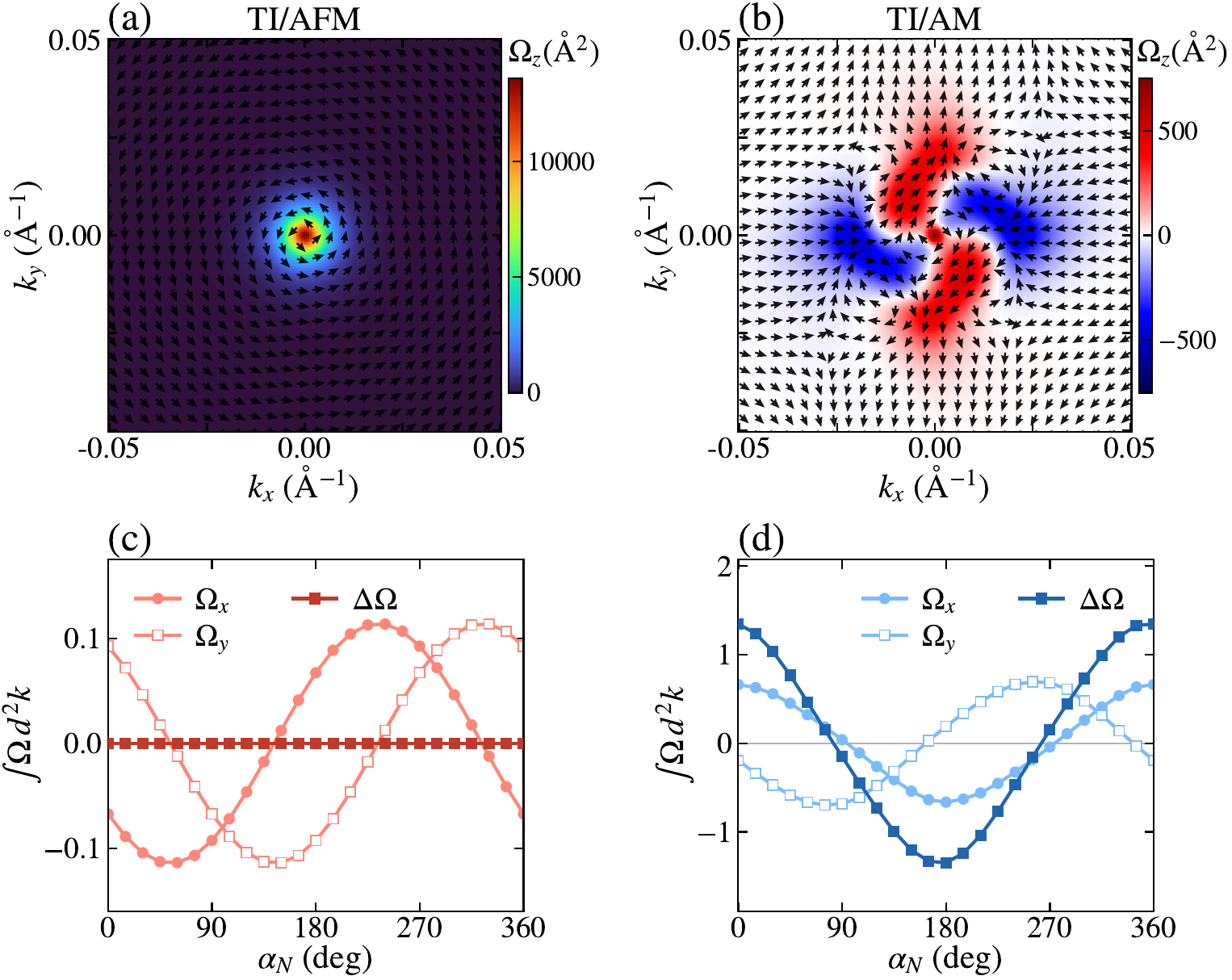,trim=0.2in 0.2in 0.2in 0.2in,clip=false, width=86mm}
\caption{Berry-curvature plots for the slab geometry. (a)--(b) show the momentum-resolved Berry curvature for a N\'eel vector oriented along $\hat{z}$. The color scale denotes the out-of-plane component $\Omega_z$, while the arrows indicate the in-plane components $(\Omega_x,\Omega_y)$. (c)--(d) show the Berry-curvature integral as a function of the in-plane N\'eel-vector rotation angle $\alpha_N$, where $\alpha_N$ is measured from the $x$ axis. Panels (a) and (c) correspond to the TI/AFM configuration, whereas panels (b) and (d) correspond to the TI/AM configuration. Other parameters are N$_{\mathrm{TI}}=8$, N$_{\mathrm{AFM}}$/N$_{\mathrm{AM}}=4$ (number of RuO$_2$ layers in the TI/AFM and TI/AM configurations), $|\mathbf{J}|=0.20$~eV, $\mu=0.02~\mathrm{eV}$, $t_{a1}=0.03$, $t_{a2}=0.05$, $t_{b1}=0.01$, and $t_{b2}=0.02$~eV.}
\label{fig2}
\vspace{-4mm}
\end{center}
\end{figure}

We first examine how the interface modifies the momentum-space Berry curvature $\boldsymbol{\Omega}(\mathbf{k})$. In a topological insulator with broken time-reversal symmetry (TRS), a gap opens at $\Gamma$. This produces a strong peak in the out-of-plane component $\Omega_z$. The in-plane components form a vortex texture that is characteristic of a spin--momentum-locked Dirac state. To compare antiferromagnet (AFM) and altermagnet (AM) proximity effects, we use the same RuO$_2$ slab Hamiltonian in both cases. For the AFM case, we turn off the altermagnetic bond order and the rutile spin--orbit coupling ($t_6=t_7=\lambda=0$). We also couple the TI orbitals equally to the two Ru sublattices (Appendix~\ref{appendix:slab_model}). This choice isolates the role of the $B_{2g}$ bond order. Figure~\ref{fig2}(a) shows $\boldsymbol{\Omega}(\mathbf{k})$ for a TI coupled to an AFM with the N\'eel vector along $\hat{z}$.
When a finite altermagnetic splitting is present [Fig.~\ref{fig2}(b)], $\boldsymbol{\Omega}(\mathbf{k})$ develops a clear $d$-wave-like modulation. The in-plane components remain vortex-like. The out-of-plane component shows a peak at the $\Gamma$ point on top of a mixed $d$-wave pattern. This anisotropic texture arises from the combined effect of $B_{2g}$ bond order and the reduced symmetry at the interface. The $B_{2g}$ bond order also makes the proximitized band structure anisotropic, which gives rise to the unconventional harmonics in the zero-field planar Hall response discussed below.
% Unless stated otherwise, we fix $t_{a1}=0.03$, $t_{a2}=0.05$, $t_{b1}=0.01$, and $t_{b2}=0.02$~eV.

Next, we consider the case in which the N\'eel vector has only in-plane components, $\mathbf{J}=J\,(\cos\alpha_N, \sin \alpha_N, 0)$. Scanning the N\'eel-vector orientation $\alpha_N$ probes the anisotropy in this geometry. Since the N\'eel vector lies in the plane, the slab is symmetric under $C_{2z}$ combined with time reversal, enforcing $\Omega_z(\mathbf{k})=0$. In the AFM case, the Brillouin-zone integral of the in-plane Berry-curvature components satisfies $\Omega_x(\alpha_N)=\Omega_y(\alpha_N+90^\circ)$, as shown in Fig.~\ref{fig2}(c). This follows from the preservation of fourfold rotational symmetry about the $z$ axis ($C_{4z}$). When the altermagnetic spin splitting is present, this constraint is lifted. The proximity-induced anisotropy can be quantified by defining
\begin{equation}
    \Delta \Omega=\Omega_x(\alpha_N)-\Omega_y(\alpha_N+90^\circ).
\end{equation}
The angular dependence of $\Delta \Omega$ under broken $C_{4z}$ symmetry is shown in Fig.~\ref{fig2}(d).

\subsection{Selection rules}
\label{sec:symmetry}

Before discussing the numerical results, we establish two exact symmetry relations that determine the allowed harmonics. In each geometry, we rotate a single time-reversal-odd vector. This is either the in-plane N\'eel vector ($\xi=\alpha_N$) or the in-plane magnetic field ($\xi=\varphi_B$).

(i) The slab is invariant under a twofold rotation $C_{2z}$, which gives
\begin{equation}
\sigma_{xy}(\xi+\pi)=\sigma_{xy}(\xi),
\label{eq:C2}
\end{equation}
so only even harmonics are allowed in both TI/AFM and TI/AM.

(ii) A fourfold rotation $C_{4z}$ acts jointly on momentum, spin, and the rotating vector. If it does not exchange the Ru sublattices, it changes the sign of the $B_{2g}$ hoppings $t_6$ and $t_7$ and the rutile spin--orbit coupling $\lambda$. Thus,
\begin{equation}
\sigma_{xy}\!\left(\xi+\tfrac{\pi}{2};\,t_6,t_7,\lambda\right)
=-\sigma_{xy}\!\left(\xi;\,-t_6,-t_7,-\lambda\right).
\label{eq:parity_main}
\end{equation}

The planar Hall response can be written as $\sigma_{xy}=\sigma^{+}+\sigma^{-}$. The two terms are even and odd under $(t_6,t_7,\lambda)\to(-t_6,-t_7,-\lambda)$. The even part $\sigma^{+}$ includes harmonics with $n\equiv2\,(\mathrm{mod}\,4)$, while the odd part $\sigma^{-}$ includes harmonics with $n\equiv0\,(\mathrm{mod}\,4)$.
For a TI/AFM configuration with $t_6=t_7=\lambda=0$, the response is governed by $\sigma^{+}$. Therefore,
\begin{equation}
\sigma_{xy}\!\left(\xi+\tfrac{\pi}{2}\right)=-\sigma_{xy}(\xi),
\label{4_fold_sxy}
\end{equation}
which enforces that only harmonics with $n=2,6,10,\dots$ are permitted. At a TI/AM interface, both $\sigma^{+}$ and $\sigma^{-}$ are symmetry allowed. In this case, the $\pi/2$ antisymmetry is lost and Eq.~(\ref{4_fold_sxy}) no longer holds.
However, in bulk RuO$_2$ the presence of the $4_2$ screw symmetry restores the sign change under a $\pi/2$ rotation. This allows only $\sigma^{+}$ to contribute. At the interface, broken screw symmetry allows contributions from both $\sigma^{+}$ and $\sigma^{-}$. Therefore, the appearance of harmonics with $n\equiv0\,(\mathrm{mod}\,4)$ provides a signature of the $B_{2g}$ bond order and interfacial symmetry breaking. Table~\ref{tab:harmonics} summarises the corresponding selection rules and harmonic amplitudes.

\subsection{Planar Hall response}

We investigate the planar Hall response under zero-field and finite-field conditions for three rotation geometries. (1) At zero field, we consider two Néel-vector rotation configurations: (a) an in-plane rotation, described by the azimuthal angle $\alpha_N$ measured from the $x$ axis, with $\mathbf{J}=J(\cos\alpha_N,\sin\alpha_N,0)$; and (b) an out-of-plane rotation, described by the polar angle $\theta_N$ measured from the $z$ axis, with $\mathbf{J}=J(\sin\theta_N,0,\cos\theta_N)$. (2) At finite field, the in-plane magnetic field is rotated by angle $\varphi_B$ measured from the $x$ axis, keeping the Néel vector fixed along the $z$ direction, $\mathbf{J}=J(0,0,1)$. The magnetic field is parametrized as $\mathbf{B}=B(\cos\varphi_B,\sin\varphi_B,0)$.
For each geometry, we compare the TI/AFM and TI/AM configurations. The angular dependence of the transverse conductivity is analysed in terms of a Fourier harmonic expansion.
\begin{equation}
\begin{split}
\sigma_{xy}(\xi)&=\sigma^{0}_{xy}+\sum_{n\ge 1}\bigl[c_{n}\cos(n\xi)+s_{n}\sin(n\xi)\bigr]\\
&=\sigma^{0}_{xy}+\sum_{n\ge 1}A_{n}\sin\!\left(n\xi+\phi_{n}\right),
\end{split}
\label{eq:harm}
\end{equation}
where $\xi\in\{\alpha_N,\theta_N,\varphi_B\}$, $A_n=\sqrt{c_n^2+s_n^2}$, and $\tan\phi_n=c_n/s_n$. The zeroth harmonic $\sigma_{xy}^0$ is the transverse signal that survives averaging over the rotation angle.

\subsubsection{N\'eel-vector rotation at zero field}

\paragraph{In-plane rotation}

\begin{figure}[t]
\begin{center}
\vspace{-0mm}
\epsfig{file=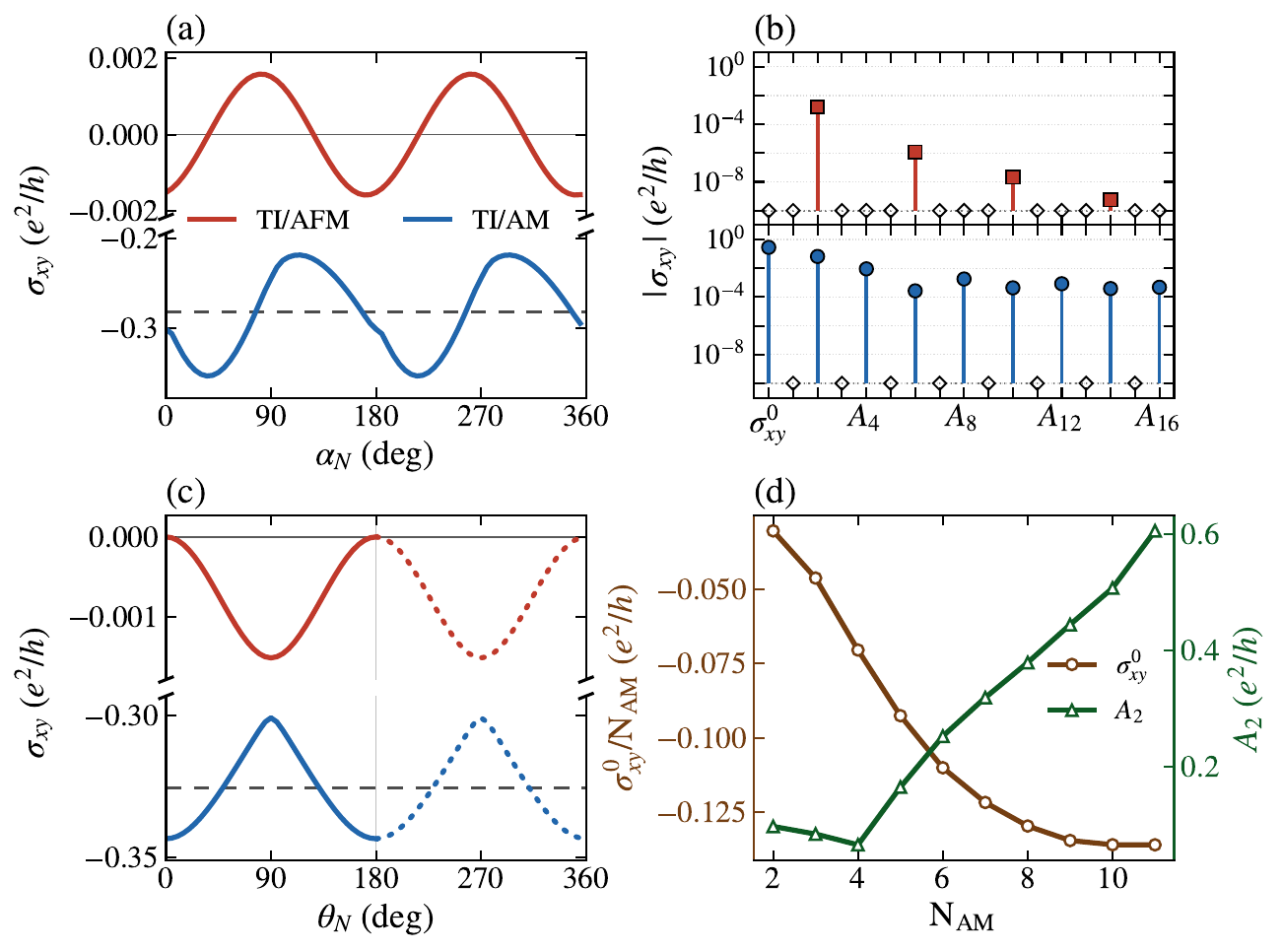,trim=0.2in 0.2in 0.2in 0.2in,clip=false, width=86mm}
\caption{%
Zero-field planar Hall response of the heterostructure under rotation of the N\'eel vector. (a)~$\sigma_{xy}$ as a function of the in-plane N\'eel angle $\alpha_N$. (b)~Harmonic analysis of the planar Hall response as given in Eq.~\eqref{eq:harm}. The open diamonds mark harmonics below the numerical noise floor.
(c)~$\sigma_{xy}$ as a function of the out-of-plane N\'eel angle $\theta_N$ at fixed azimuthal angle $\alpha_N=0^{\circ}$. The dotted segment repeats the computed data for $0^{\circ}\le\theta_N\le180^{\circ}$, since $\sigma_{xy}(\theta_N+\pi)=\sigma_{xy}(\theta_N)$.
Panels (a)--(c) are shown for both TI/AFM (red) and TI/AM (blue) configurations. The dashed lines mark the offset $\sigma^0_{xy}$.
(d)~Thickness dependence of the per-layer offset $\sigma^0_{xy}/\mathrm{N_{AM}}$ (left axis) and the second-harmonic amplitude $A_2$ (right axis) for the TI/AM configuration.
All other parameters are $\mathrm{N_{TI}}=8$ and $\mathrm{N_{AFM}}/\mathrm{N_{AM}}=4$ in (a)--(c),
$k_{B}T=5$~meV, $\mu=-0.08$~eV, $\tau_{\mathrm{r}}=10^{-13}$~s, $|\mathbf{J}|=0.20$~eV, $t_{a1}=0.03$, $t_{a2}=0.05$, $t_{b1}=0.01$, and $t_{b2}=0.02$~eV.}
\label{fig3}
\vspace{-4mm}
\end{center}
\end{figure}

At $B=0$, the only non-zero contribution comes from the Drude conductivity of the proximitized bands, i.e., the velocity term in Eq.~\eqref{eq:sigma}. Thus, the angular dependence of the planar Hall response directly reflects how the band structure evolves as the N\'eel vector is rotated. The microscopic origin of zero-field planar Hall effect is explained using a minimal model of the TI/AM interface in Appendix~\ref{app:minimal}. The analysis shows how the anisotropic deformation of the Fermi contour and the resulting velocity anisotropy generate the responses discussed below.

For the TI/AFM configuration, the $n=2$ harmonic dominates, as shown in Fig.~\ref{fig3}(a), with amplitude $A_2\sim10^{-3}\,e^2/h$. Only harmonics with $n\equiv2\ (\mathrm{mod}\ 4)$ are symmetry-allowed in this case, which is confirmed by our numerical results. Harmonics with $n\equiv0\ (\mathrm{mod}\ 4)$ vanish to numerical precision, whereas those with $n\equiv2\ (\mathrm{mod}\ 4)$ remain finite and decay exponentially, as shown in Fig.~\ref{fig3}(b). We set spin--orbit coupling (SOC) to zero in the AFM model because a finite SOC only changes the magnitude of the second harmonic, while the symmetry-allowed harmonics remain unchanged.
In the TI/AM case, harmonics of both classes are allowed. As discussed in Sec.~\ref{sec:symmetry}, this is a consequence of screw-symmetry breaking at the interface. The second-harmonic amplitude ($A_2\sim10^{-2}\,e^2/h$) is more than an order of magnitude larger than the $\sim10^{-3}\,e^2/h$ value in the TI/AFM case. $A_2$ is not directly comparable between the two models because SOC is present only in the TI/AM case. Setting $\lambda=0$ in the TI/AM model retains a finite offset of order $10^{-1}\,e^2/h$ and $A_4\neq0$, confirming that both originate from the $B_{2g}$ bond order. The key qualitative signature is the appearance of harmonics with $n\equiv0\,(\mathrm{mod}\,4)$ and the loss of $\pi/2$ antisymmetry in Eq.~\eqref{4_fold_sxy}. We find that the zeroth harmonic $\sigma^0_{xy}$, of order $10^{-1}\,e^2/h$, is larger than the second harmonic $A_2$. The harmonic decomposition in Fig.~\ref{fig3}(b) gives $A_4\sim10^{-2}$, $A_6\sim10^{-4}$, and $A_8\sim10^{-3}\,e^2/h$. For harmonics after $A_8$, the calculated amplitudes gradually decrease. A layer-resolved analysis confirms that the fourth harmonic originates at the interface (Appendix~\ref{app:harmonics}).

Figure~\ref{fig3}(d) shows the thickness dependence of the zeroth and second harmonics. We plot the offset per RuO$_2$ layer, $\sigma_{xy}^{0}/\mathrm{N_{AM}}$, together with the second-harmonic amplitude $A_2$. The magnitude of the offset per layer increases with thickness and approaches saturation for $\mathrm{N_{AM}}\approx 9$--10, where it is of order $10^{-1}\,e^2/h$. Consequently, the total offset becomes approximately proportional to the number of RuO$_2$ layers in this thickness regime. In contrast, $A_2$ varies weakly up to $\mathrm{N_{AM}}=4$ and then grows approximately linearly with increasing thickness. Because the conductivity is evaluated for the whole slab, each additional RuO$_2$ layer adds RuO$_2$-derived subbands at the Fermi level, adding contributions to the total response. Thus, the offset and the second harmonic show distinct thickness dependences, reflecting how the individual layers contribute differently to the planar Hall response.

\paragraph{Out-of-plane rotation}

We next examine the planar Hall response as the N\'eel vector tilts out of the plane at a fixed azimuthal angle. We consider $\mathbf{J}=J(\sin\theta_N,0,\cos\theta_N)$, as shown in Fig.~\ref{fig3}(c). Under $C_{2z}$ rotation, $J_z$ remains unchanged while $J_x$ changes sign. This gives $\sigma_{xy}(-\theta_N)=\sigma_{xy}(\theta_N)$. In addition, the Onsager relation requires $\sigma_{xy}(\theta_N+\pi)=\sigma_{xy}(\theta_N)$ for the symmetric conductivity. Together, these symmetries allow only even cosine harmonics,
\begin{equation}
\sigma_{xy}(\theta_N)=\sigma_{xy}^{0}+\sum_{k\geq1}c_{2k}\cos 2k\theta_N .
\label{eq:theta_harm}
\end{equation}
These selection rules apply to both TI/AFM and TI/AM configurations. For TI/AFM, the response follows an almost pure $\cos2\theta_N-1$ dependence. The offset and $A_2$ are both of order $10^{-3}\,e^2/h$ and nearly equal in magnitude, while $A_4$ is two orders of magnitude smaller ($\sim10^{-5}\,e^2/h$). In contrast, the TI/AM response contains significantly larger higher harmonics. Its second harmonic is of order $10^{-2}\,e^2/h$, while $A_4$, $A_6$, and $A_8$ are of order $10^{-3}\,e^2/h$. These contributions decay gradually with increasing harmonic order. The enhanced harmonics in TI/AM arise from the combined effects of interfacial altermagnetic bond order and SOC.

\subsubsection{Field rotation at fixed N\'eel vector}
\label{sec:field}

In a topological insulator, the planar Hall effect (PHE) originates from the shift and tilt of the Dirac cone induced by an in-plane magnetic field. Coupling a TI to an altermagnet introduces additional anisotropic contributions to the tilt, due to the interfacial exchange coupling and the \(B_{2g}\) bond order. These terms lead to an additional contribution to the planar Hall response. We discuss the microscopic origin of bond-order-dependent modifications analytically in Appendix~\ref{app:field}.

\begin{figure}[t]
\begin{center}
\vspace{-0mm}
\epsfig{file=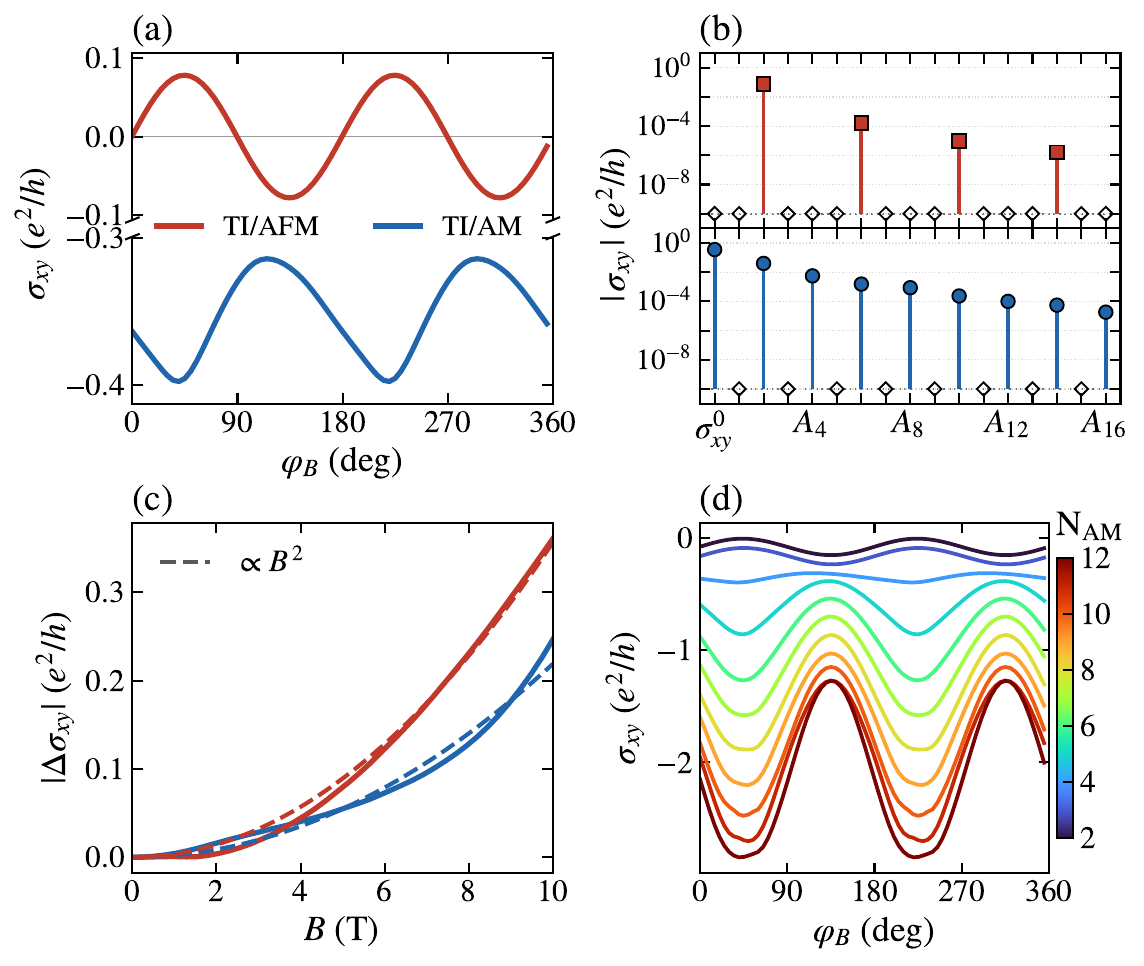,trim=0.2in 0.2in 0.2in 0.2in,clip=false, width=86mm}
\caption{%
  Finite-field planar Hall response with the N\'eel vector fixed along the $z$ axis ($\mathbf{J}\parallel\hat{z}$) while the external magnetic field is rotated within the plane.
  (a)~$\sigma_{xy}$ as a function of the field angle $\varphi_B$.
  (b)~Harmonic amplitudes [Eq.~\eqref{eq:harm}] corresponding to panel (a).
  (c)~Field-induced part of the planar Hall conductivity, $|\sigma_{xy}(B)-\sigma_{xy}(0)|$, at $\varphi_B=45^{\circ}$ as a function of the field magnitude $B$. Dashed curves are $B^{2}$ fits over $0\le B\le10$~T. Panels (a)--(c) are shown for both TI/AFM (red) and TI/AM (blue) configurations.
  (d)~Angular dependence $\sigma_{xy}(\varphi_B)$ for different altermagnet thicknesses $\mathrm{N_{AM}}$ (color scale).
  We use $B=5$~T in panels (a), (b), and (d). All other parameters are the same as in Fig.~\ref{fig3}.}
\label{fig4}
\vspace{-4mm}
\end{center}
\end{figure}

We now examine the planar Hall response as the external in-plane magnetic field is rotated, shown in Fig.~\ref{fig4}(a)-(b). The N\'eel vector is fixed along the out-of-plane direction ($\mathbf{J}\parallel\hat z$), and the field magnitude is set to $B=5$~T. For the TI/AFM configuration, the field induces a conventional planar Hall signal with $\sigma_{xy}\propto B^2\sin2\varphi_B$. The second harmonic is of order $10^{-1}\,e^2/h$, more than an order of magnitude larger than its zero-field value. In this case, our numerical results confirm the absence of symmetry-forbidden harmonics with $n\equiv0\,(\mathrm{mod}\,4)$. Also, the allowed harmonics with $n\equiv2\,(\mathrm{mod}\,4)$ are enhanced compared to the zero-field case, consistent with the increase in the Hall response induced by the applied external field.
For the TI/AM configuration, harmonics of both classes are symmetry-allowed, as in the case of N\'eel-vector rotation. Our numerical results confirm the presence of the allowed harmonics. The harmonic amplitudes decay smoothly with increasing harmonic order. The offset is of order $10^{-1}\,e^2/h$, $A_2$ is of order $10^{-2}\,e^2/h$, and $A_4$, $A_6$, and $A_8$ are of order $10^{-3}\,e^2/h$. The fourth harmonic is thus about an order of magnitude smaller than the second. In the low-field regime, this ratio varies as $B^2$ and also depends on the chemical potential $\mu$ (Appendix~\ref{app:field}).

\begin{figure}[t]
\begin{center}
\vspace{-0mm}
\epsfig{file=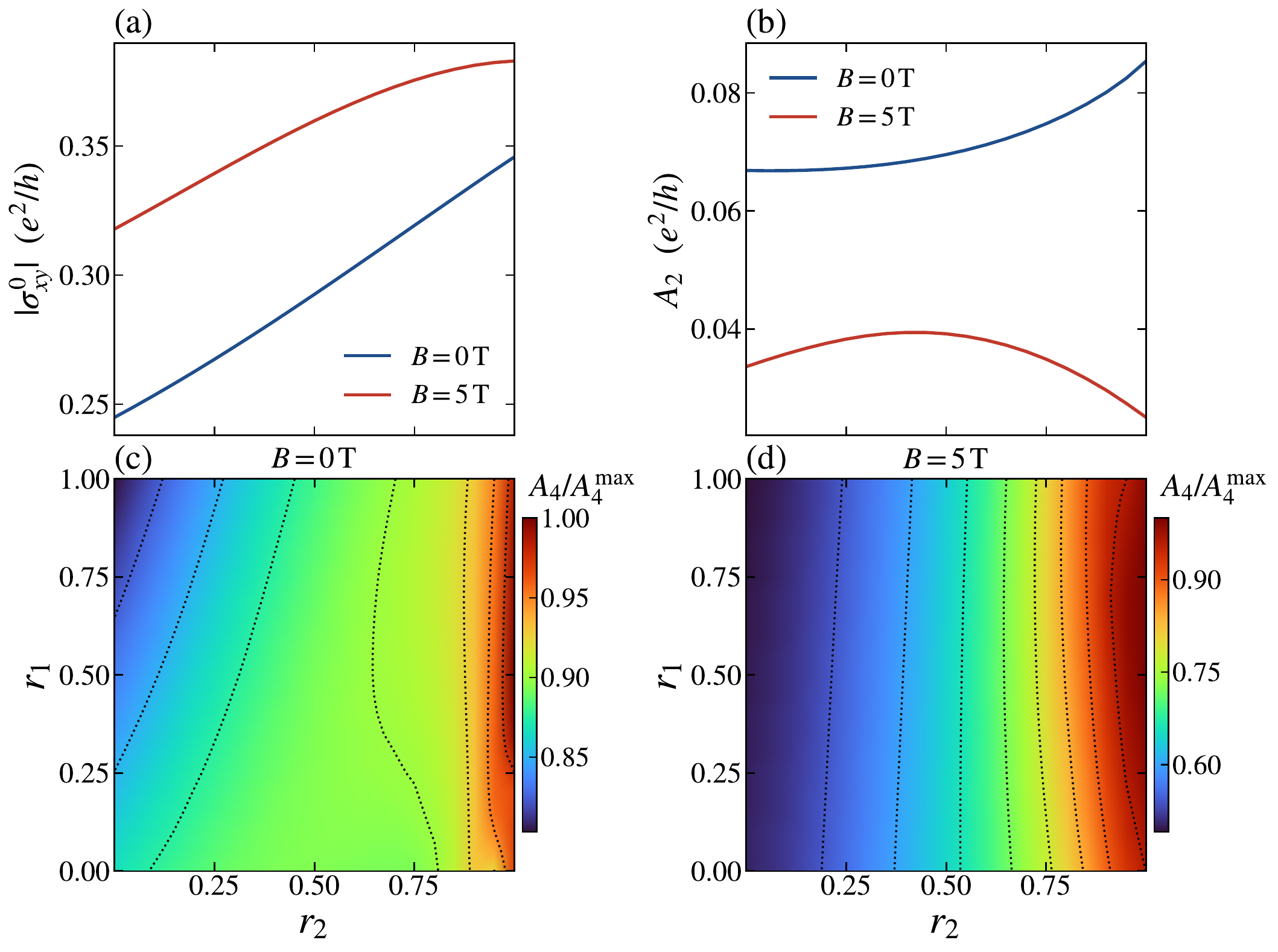,trim=0.2in 0.2in 0.2in 0.2in,clip=false, width=86mm}
\caption{Planar Hall response with sublattice-anisotropic interfacial hopping. (a) Magnitude of the offset $|\sigma_{xy}^{0}|$ and (b) second-harmonic amplitude $A_2$, in units of $e^2/h$, as functions of $r_2$. The blue and red curves correspond to N\'eel-vector rotation at $B=0$ and field rotation at $B=5$~T, respectively. Solid lines show the average over $r_1$, and the shaded bands show its range. (c),(d) Normalized fourth-harmonic amplitude $A_4/A_4^{\max}$, where $A_4^{\max}$ is the maximum of $A_4$ over the $(r_1,r_2)$ plane for the given rotation geometry, in the $(r_2,r_1)$ parameter space for (c) N\'eel-vector rotation at $B=0$ and (d) field rotation at $B=5$~T. The harmonics are defined in Eq.~\eqref{eq:harm}. All other parameters are the same as in Fig.~\ref{fig3}.}
\label{fig5}
\vspace{-4mm}
\end{center}
\end{figure}

Figure~\ref{fig4}(c) shows the field-induced change in the Hall response, $|\sigma_{xy}(B)-\sigma_{xy}(0)|$, at a fixed field angle of $\varphi_B=45^\circ$. For TI/AFM, the planar Hall response shows a quadratic dependence on $B$. For TI/AM, the response is quadratic only at low fields and clearly deviates from the $B^2$ law at slightly higher fields. This behaviour reflects the interface-induced contributions from the altermagnet. We plot the absolute value to account for the opposite signs of the field-induced responses. The zero-field conductivity is subtracted to remove the offset in TI/AM, allowing a direct comparison of the field-dependent contributions.
The thickness dependence in Fig.~\ref{fig4}(d) reveals a competition between contributions to the twofold harmonic. While the magnitude of the offset increases with $\mathrm{N_{AM}}$, the twofold coefficient changes sign between $\mathrm{N_{AM}}=3$ and $4$. At $\mathrm{N_{AM}}=4$, the twofold contribution is strongly reduced, so that the fourfold component becomes noticeable ($A_4/A_2\approx0.14$, Table~\ref{tab:harmonics}). We attribute this behaviour to the competition between a TI-derived tilt term and a bond-order contribution of opposite sign. The latter grows with the number of RuO$_2$-derived bands at the Fermi level. As discussed in Appendix~\ref{app:field}, a field-induced modulation of the $d$-wave exchange mass provides a possible microscopic origin for this contribution.

\begin{table*}[t]
\caption{\label{tab:harmonics}%
Harmonic decomposition of the planar Hall conductivity $\sigma_{xy}$ for TI/AFM and TI/AM in three rotation geometries. The harmonic amplitudes $A_n$ are defined in Eq.~\eqref{eq:harm}. The ratio $A_4/A_2$ measures the relative strength of the fourth harmonic. The parity column indicates the parity of the PHC contributions under bond-order reversal [Eq.~\eqref{eq:parity_main}]. For the in-plane rotation geometries in (a) and (c), the TI/AFM interface supports even-parity contributions with $n\equiv 2\,(\mathrm{mod}\,4)$. In contrast, the TI/AM interface supports contributions of both parities with $n\equiv 0,2\,(\mathrm{mod}\,4)$. For $\xi=\theta_N$, $C_{4z}$ does not map the trajectory onto itself, and no parity is assigned. All conductivity values are given in units of $e^2/h$. ``0'' denotes values below $10^{-12}\,e^2/h$. The parameters used here are ${\rm N_{TI}}=8$, ${\rm N_{AM}}=4$, $t_{a1}=0.03$, $t_{a2}=0.05$, $t_{b1}=0.01$, $t_{b2}=0.02$~eV, $|\mathbf{J}|=0.20$~eV, $\mu=-0.08$~eV, $k_BT=5$~meV, and $\tau_{\mathrm{r}}=10^{-13}\,$s.}
\begin{ruledtabular}
\begin{tabular}{lllrrrrrr}
System & Parity & Allowed $n$
 & $\sigma^0_{xy}$ & $A_2$ & $A_4$ & $A_6$ & $A_8$ & $A_4/A_2$ \\
\colrule
\multicolumn{9}{l}{(a) In-plane N\'eel rotation, $\xi=\alpha_N$, $B=0$}\\
TI/AFM & $\sigma^{+}$
       & $~~~2\,(\mathrm{mod}\,4)$
       & 0 & $1.6{\times}10^{-3}$ & 0
       & $1.2{\times}10^{-6}$ & 0 & 0 \\
TI/AM  & $\sigma^{+} + \sigma^{-}$
       & $0,2\,(\mathrm{mod}\,4)$
       & $-0.28$ & $6.6{\times}10^{-2}$ & $9.0{\times}10^{-3}$
       & $2.7{\times}10^{-4}$ & $1.8{\times}10^{-3}$ & 0.14 \\
\colrule
\multicolumn{9}{l}{(b) Out-of-plane N\'eel rotation, $\xi=\theta_N$, $\alpha_N=0$, $B=0$ (cosines only)}\\
TI/AFM & --
       & $~~~0\,(\mathrm{mod}\,2)$
       & $-7.4{\times}10^{-4}$ & $7.6{\times}10^{-4}$
       & $1.3{\times}10^{-5}$
       & $2.7{\times}10^{-6}$ & $8.5{\times}10^{-7}$ & 0.02 \\
TI/AM  & --
       & $~~~0\,(\mathrm{mod}\,2)$
       & $-0.33$ & $2.0{\times}10^{-2}$
       & $2.5{\times}10^{-3}$
       & $1.2{\times}10^{-3}$ & $5.9{\times}10^{-4}$ &  0.13 \\
\colrule
\multicolumn{9}{l}{(c) Field rotation, $\xi=\varphi_B$, $B=5\,$T, $\mathbf{J}\parallel\hat{z}$}\\
TI/AFM & $\sigma^{+}$
       & $~~~2\,(\mathrm{mod}\,4)$
       & 0 & $7.8{\times}10^{-2}$ & 0
       & $1.6{\times}10^{-4}$ & 0 & 0 \\
TI/AM  & $\sigma^{+} + \sigma^{-}$
       & $0,2\,(\mathrm{mod}\,4)$
       & $-0.35$ & $3.9{\times}10^{-2}$
       & $5.5{\times}10^{-3}$
       & $1.5{\times}10^{-3}$ & $8.6{\times}10^{-4}$ & 0.14 \\
\end{tabular}
\end{ruledtabular}
\end{table*}

\subsection{Sublattice anisotropy}

We next investigate the influence of sublattice-dependent interfacial hopping on the planar Hall response. Since the dominant harmonic at the TI/AFM interface, $A_2$, is independent of the sublattice anisotropy in the interfacial hopping, we focus on the TI/AM interface. The hopping anisotropy is parametrised by $r_1=t_{b1}/t_{a1}$ and $r_2=t_{b2}/t_{a2}$, which quantify the relative coupling to the two sublattices in the $P1^{+}_z$ and $P2^{-}_z$ TI orbital channels, respectively. With $t_{a1}$ and $t_{a2}$ fixed, we vary $t_{b1}$ and $t_{b2}$ from zero to $t_{a1}$ and $t_{a2}$, respectively. Thus, $(r_1,r_2)=(0,0)$ corresponds to coupling only to the $A$ sublattice, while $(r_1,r_2)=(1,1)$ represents the sublattice-symmetric limit. Increasing either ratio also enhances the total interfacial coupling. We consider two rotation geometries: in-plane N\'eel-vector rotation ($\xi=\alpha_N$) at zero field, and in-plane magnetic-field rotation ($\xi=\varphi_B$) at $B=5$~T with the N\'eel vector fixed along $\hat{z}$. 

Figure~\ref{fig5} shows how the zeroth, second, and fourth harmonics depend on the two hopping ratios. For N\'eel-vector rotation at zero field, Figs.~\ref{fig5}(a) and \ref{fig5}(b) show $|\sigma^0_{xy}|$ and $A_2$ as functions of $r_2$, averaged over $r_1$. The offset grows linearly with $r_2$ and is almost insensitive to $r_1$, whereas $A_2$ grows nonlinearly and varies slightly with $r_1$. Under field rotation at $B=5$~T, the offset is larger, controlled mainly by $r_2$, and is maximum toward the sublattice-symmetric limit. The second harmonic behaves differently. It is smaller than at zero field, varies nonmonotonically with $r_2$, and decreases toward the sublattice-symmetric limit. These opposite trends of $A_2$ reflect its different origins in the two rotation geometries. Under N\'eel-vector rotation, $A_2$ originates from the exchange-induced deformation of the Fermi contour, whereas under field rotation it results from the competition between a TI-derived tilt contribution and a bond-order contribution of opposite sign (Appendix~\ref{app:field}). The fourth harmonic depends only weakly on both ratios at zero field [Fig.~\ref{fig5}(c)]. At finite field, it becomes strongly sensitive to $r_2$ but remains nearly independent of $r_1$ [Fig.~\ref{fig5}(d)]. In conclusion, the three harmonics respond differently to sublattice anisotropy, and their dependence is decided by the hopping in the $P2_z^{-}$ channel.

\section{Discussion}

The planar Hall effect at a TI/AM interface provides a distinct transport signature of altermagnetic bond order. The combined effect of $B_{2g}$ bond order and the breaking of screw symmetry at the interface leads to an unconventional planar Hall response. The harmonic content of the PHC is determined by its parity under bond-order reversal. Even parity allows only $n\equiv2\,(\mathrm{mod}\,4)$ harmonics, whereas odd parity allows additional $n\equiv0\,(\mathrm{mod}\,4)$ harmonics. Broken screw symmetry, together with the $B_{2g}$ bond order at the TI/AM interface, allows both even- and odd-parity contributions. In contrast, the TI/AFM interface supports only the even-parity harmonics. These selection rules govern the planar Hall response for both N\'eel-vector rotation at zero field and in-plane field rotation with the N\'eel vector fixed. However, the underlying mechanisms differ in the two cases. In the former, the PHE arises from the changing orientation of the N\'eel vector relative to the crystal-fixed bond order. In the latter, field rotation induces an additional field- and bond-order-dependent tilt of the Dirac states. Further analysis of sublattice anisotropy shows the sensitivity of the harmonics to interfacial hopping. Overall, these findings show that the PHE provides a promising route to probing altermagnetic bond order at interfaces. The symmetry-based selection rules can also be extended to other topological-insulator interfaces with the same bond-order symmetry, which suggests new possibilities for detecting and controlling altermagnetic signatures through interfacial transport.

\section*{Acknowledgements}
JS acknowledges support from the Ministry of Education, Government of India, through a research fellowship. NM acknowledges support through the faculty initiation grant from Indian Institute of Technology Roorkee  (No. IITR/SRIC/2116/FIG) and Start-up Research Grant from SERB, Government of India  (No. SRG/2023/001188). The authors acknowledge the National Supercomputing Mission for providing computing resources of `PARAM Ganga' at the Indian Institute of Technology Roorkee, which is implemented by C-DAC and supported by the Ministry of Electronics and Information Technology and Department of Science and Technology, Government of India.

\appendix

\begin{figure*}[t]
\begin{center}
\vspace{-0mm}
\epsfig{file=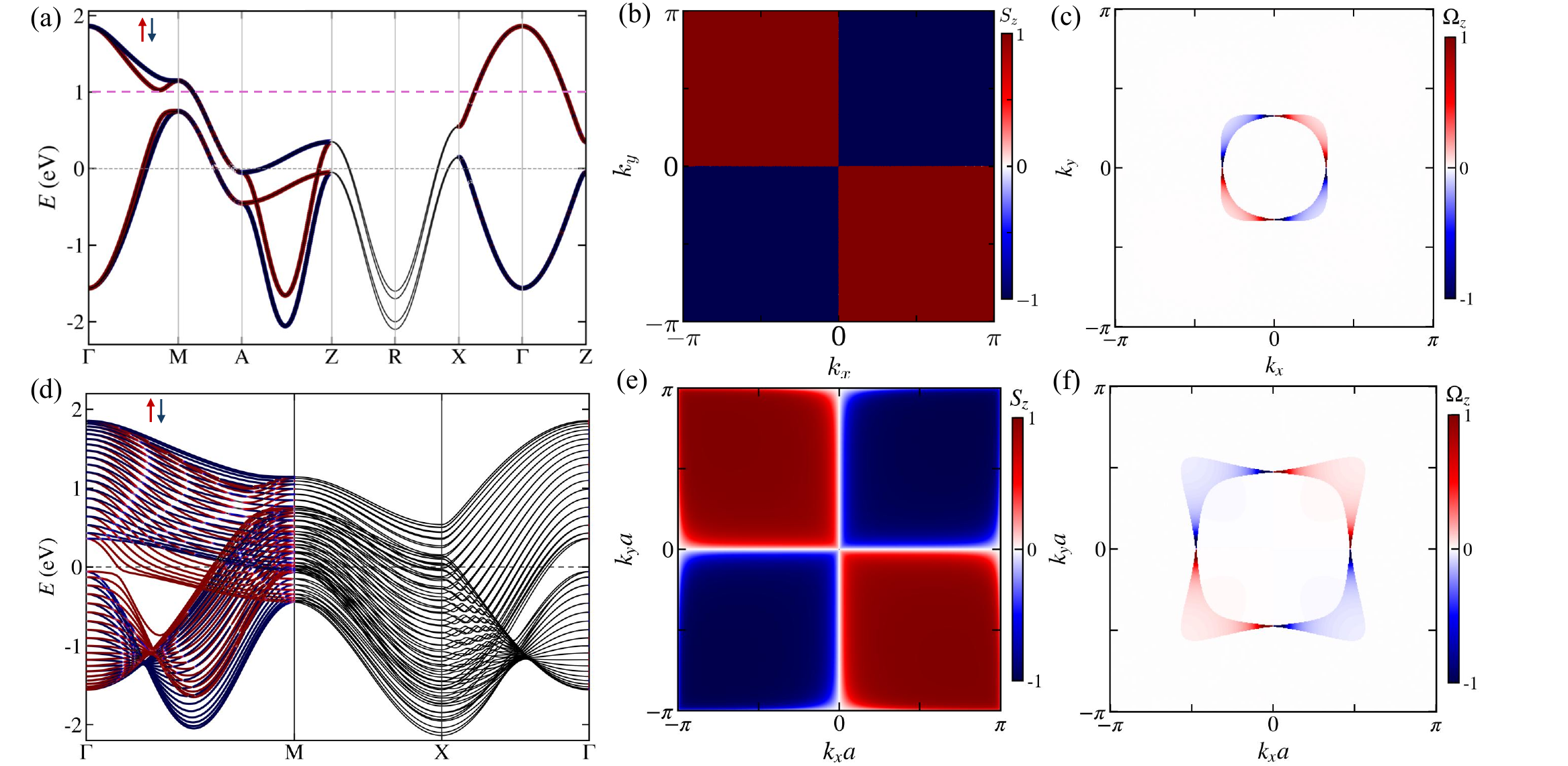,trim=0.1in 0.2in 0.5in 0.5in,clip=false, width=168mm}
\caption{Electronic structure of RuO$_2$ in the bulk (top row) and in the slab geometry (bottom row). (a) Bulk band structure (Eq.~\eqref{eq:H_AM_bulk}) along the high-symmetry path $\Gamma$--M--A--Z--R--X--$\Gamma$--Z, colored by the spin polarization $S_z$ (red: $\uparrow$, blue: $\downarrow$); the dashed magenta line marks $\mu=1.0$~eV. (b) $S_z$ corresponding to the lowest band and (c) out-of-plane Berry curvature $\Omega_z$ over the $(k_x,k_y)$ plane. (d) Band structure along $\Gamma$--M--X--$\Gamma$  with $\mathrm{N_{AM}}=20$, (e) $S_z$ for $\mathrm{N_{AM}}=1$, and (f) $\Omega_z$ for $\mathrm{N_{AM}}=2$, for the slab model given by Eq.~\eqref{eq:Hslab_AM_matrix}. $\Omega_z$ in (c) and (f) is normalized to its maximum value and calculated for $\mu=1.0~$eV.}
\label{fig6}
\vspace{-4mm}
\end{center}
\end{figure*}

\section{Slab model for RuO$_2$}
\label{appendix:slab_model}

The RuO$_2$ layers are modeled using the minimal four-band bulk Hamiltonian proposed by Roig~\textit{et al.}~\cite{Roig2024} for space group $P4_2/mnm$ in the basis $\Psi_{\mathbf{k}}=(\psi_{A\uparrow},\psi_{A\downarrow},\psi_{B\uparrow},\psi_{B\downarrow})^{\top}$,

\begin{equation}
\begin{split}
H_{\mathrm{AM}}(\mathbf{k}) &=
\varepsilon_0(\mathbf{k})\,\tau_0\sigma_0
+ t_x(\mathbf{k})\,\tau_x\sigma_0
+ t_z(\mathbf{k})\,\tau_z\sigma_0 \\
&\quad + \tau_y\,\boldsymbol{\lambda}(\mathbf{k})\!\cdot\!\boldsymbol{\sigma}
+ \tau_z\,\mathbf{J}\!\cdot\!\boldsymbol{\sigma},
\end{split}
\label{eq:H_AM_bulk}
\end{equation}
where $\tau_i$ and $\sigma_i$ are Pauli matrices acting on the sublattice ($A,B$) and spin space, respectively. The individual terms are defined as

\begin{align}
\varepsilon_0(\mathbf{k}) &= -\mu_{\mathrm{Ru}} + t_1(\cos k_x + \cos k_y) + t_2\cos k_z \nonumber\\
&\quad + t_3\cos k_x\cos k_y
+ t_4(\cos k_x + \cos k_y)\cos k_z \nonumber\\
&\quad + t_5\cos k_x\cos k_y\cos k_z, \nonumber\\[2pt]
t_x(\mathbf{k}) &= t_8\,\cos\tfrac{k_x}{2}\cos\tfrac{k_y}{2}\cos\tfrac{k_z}{2}, \nonumber\\[2pt]
t_z(\mathbf{k}) &= t_6\,\sin k_x\sin k_y + t_7\,\sin k_x\sin k_y\cos k_z, \nonumber\\[2pt]
\lambda_x(\mathbf{k}) &= \lambda\,\sin\tfrac{k_z}{2}\sin\tfrac{k_x}{2}\cos\tfrac{k_y}{2}, \nonumber\\[2pt]
\lambda_y(\mathbf{k}) &= -\lambda\,\sin\tfrac{k_z}{2}\sin\tfrac{k_y}{2}\cos\tfrac{k_x}{2}, \nonumber\\[2pt]
\lambda_z(\mathbf{k}) &= \lambda_z\,\cos\tfrac{k_z}{2}\cos\tfrac{k_x}{2}\cos\tfrac{k_y}{2}
(\cos k_x - \cos k_y).
\label{eq:soc_bulk}
\end{align}
Here, $\varepsilon_0(\mathbf{k})$ is the spin-independent dispersion, $t_x(\mathbf{k})$ the inter-sublattice hopping, $t_z(\mathbf{k})$ the altermagnetic hopping, $\boldsymbol{\lambda}(\mathbf{k})=(\lambda_x,\lambda_y,\lambda_z)$ the spin--orbit coupling, and $\mathbf{J}=(J_x,J_y,J_z)$ is the collinear N\'eel order parameter. The parameters are (in eV),
$ t_1=-0.05,~ t_2=0.70,~ t_3=0.50,~ t_4=-0.15, t_5=-0.40,~ t_6=-0.60,~ t_7=0.30,~ t_8=1.70,  \mu_{\mathrm{Ru}}=0.25,~\lambda=0.10,~\lambda_z=0.00,~|\mathbf{J}|=0.20$~\cite{Roig2024}. Here $\mu_{\mathrm{Ru}}$ fixes the energy of the RuO$_2$ bands relative to the TI and is distinct from the chemical potential $\mu$ of the transport calculation. Figure~\ref{fig6}(a) displays the band structure obtained from the bulk Hamiltonian, and Fig.~\ref{fig6}(b) the spin polarization of the lowest band.

We consider a slab of $\mathrm{N_{AM}}$ layers indexed by $m=1,\dots,\mathrm{N_{AM}}$, placing the Ru$_{\mathrm{A}}$ atoms at $z_{\mathrm{A}}(m)=m$ and the Ru$_{\mathrm{B}}$ atoms at $z_{\mathrm{B}}(m)=m+\tfrac12$, in units of the $c$-axis lattice constant, where $m=1$ is the interfacial layer and $z$ is measured from the interface into the RuO$_2$ slab, so that the A sublattice terminates the slab at the interface. The slab Hamiltonian follows from a partial Fourier transform of the bulk model along $c$, with the in-plane momentum $\mathbf{k}_{\parallel}$ remaining a good quantum number.

\begin{equation}
\begin{split}
H_{\mathrm{AM}}^{\mathrm{slab}}
= \sum_{\mathbf{k}_{\parallel}} \bigg[
  & \sum_{m=1}^{\mathrm{N_{AM}}} \psi^{\dagger}_{\mathbf{k},m}\,
    \mathcal{H}_0(\mathbf{k}_{\parallel})\,\psi_{\mathbf{k},m} \\
  & + \sum_{m=1}^{\mathrm{N_{AM}}-1} \Big(
    \psi^{\dagger}_{\mathbf{k},m}\,\mathcal{H}_1(\mathbf{k}_{\parallel})\,
    \psi_{\mathbf{k},m+1} + \mathrm{H.c.} \Big) \bigg].
\end{split}
\label{eq:Hslab_AM_sum}
\end{equation}
Here the layer spinor
$\psi_{\mathbf{k},m}=(c_{\mathrm{A}\uparrow}, c_{\mathrm{A}\downarrow},
c_{\mathrm{B}\uparrow}, c_{\mathrm{B}\downarrow})^{\top}_{\mathbf{k},m}$ is written in layer resolved basis $\{\ket{\mathrm{A}\uparrow,m},\ket{\mathrm{A}\downarrow,m},
\ket{\mathrm{B}\uparrow,m},\ket{\mathrm{B}\downarrow,m}\}$, spanning sublattice ($\mathrm{A},\mathrm{B}$),
spin ($\uparrow,\downarrow$), and layer index ($m=1,\dots,\mathrm{N_{AM}}$). The slab Hamiltonian takes the
block-tridiagonal matrix form
\begin{equation}
H_{\mathrm{AM}}^{\mathrm{slab}}(\mathbf{k}_{\parallel}) =
\begin{pmatrix}
\mathcal{H}_0 & \mathcal{H}_1 & & & \\
\mathcal{H}_1^\dagger & \mathcal{H}_0 & \mathcal{H}_1 & & \\
 & \mathcal{H}_1^{\dagger} & \mathcal{H}_0 & \ddots & \\
 & & \ddots & \ddots & \mathcal{H}_1\\
 & & & \mathcal{H}_1^{\dagger} & \mathcal{H}_0
\end{pmatrix}.
\label{eq:Hslab_AM_matrix}
\end{equation}
Here, $\mathcal{H}_0$ is the intra-layer Hamiltonian and $\mathcal{H}_1$ the inter-layer hopping.
Writing each block in $2\times2$ sublattice form (rows and columns ordered
$\mathrm{A},\mathrm{B}$, each entry a $2\times2$ spin matrix) and using
$c_i\equiv\cos\tfrac{k_i}{2}$, $s_i\equiv\sin\tfrac{k_i}{2}$ ($i=x,y$), the
intra- and inter-layer blocks are
\begin{align}
\mathcal{H}_0 &=
\begin{pmatrix}
  (\varepsilon+\eta)\,\sigma_0 + \mathbf{J}\!\cdot\!\boldsymbol{\sigma}
  & \chi_0 \\[6pt]
  \chi_0^{\dagger}
  & (\varepsilon-\eta)\,\sigma_0 - \mathbf{J}\!\cdot\!\boldsymbol{\sigma}
\end{pmatrix},
\label{eq:h0_AM} \\[8pt]
\mathcal{H}_1 &=
\begin{pmatrix}
  (w+\eta')\,\sigma_0 & 0 \\[6pt]
  \chi_1 & (w-\eta')\,\sigma_0
\end{pmatrix},
\label{eq:h1_AM}
\end{align}
with the sublattice-conserving dispersions and altermagnetic terms
\begin{align}
\varepsilon &= -\mu_{\mathrm{Ru}} + t_1(\cos k_x+\cos k_y) + t_3\cos k_x\cos k_y, \nonumber \\
w &= \tfrac12\big[t_2 + t_4(\cos k_x+\cos k_y) + t_5\cos k_x\cos k_y\big], \nonumber \\
\eta &= t_6\,\sin k_x\sin k_y, \qquad
\eta' = \tfrac12\,t_7\,\sin k_x\sin k_y,
\end{align}
and the sublattice-mixing block, which combines the inter-sublattice hopping
$t_8$ with the spin--orbit coupling $\lambda$,
\begin{equation}
\chi_{0,1} = \tfrac{t_8}{2}\,c_x c_y\,\sigma_0
  \mp \tfrac{\lambda}{2}\big(s_x c_y\,\sigma_x - c_x s_y\,\sigma_y\big).
\label{eq:gamma_AM}
\end{equation}
Figure~\ref{fig6}(d) shows the slab-model band structure for N$_{\mathrm{AM}}=20$ and Fig.~\ref{fig6}(e) the spin polarization for N$_{\mathrm{AM}}=1$. The spin polarization follows a $d$-wave form with nodes at $k_x=0$ and $k_y=0$, consistent with the bulk calculation. Figure~\ref{fig6}(c) and (f) show out-of-plane Berry curvature plots for bulk and slab models of RuO$_2$, respectively.

For the AFM configuration, we set $t_6$, $t_7$, and $\lambda$ to zero and impose equal coupling between the TI and the two Ru sublattices, i.e., $t_{b1}=t_{a1}$ and $t_{b2}=t_{a2}$. We make this choice because, in this case, any coupling asymmetry between sublattices does not modify the results. A standard collinear antiferromagnet exhibits spin-degenerate bulk bands, which our model reproduces with these adjustments. However, antiferromagnetic order does not preclude the presence of spin--orbit coupling. In particular, an SOC term of the form $\lambda_R\tau_z(\sin k_x\sigma_y-\sin k_y\sigma_x)$ is compatible with spin degeneracy. Adding this term does not change the selection rule of PHE and affects only the magnitude of $A_2$. Therefore, the SOC term is not included in the AFM model.

\section{Bi\texorpdfstring{$_2$}{2}Se\texorpdfstring{$_3$}{3} slab model}
\label{appendix:TI_slab}

The Bi$_2$Se$_3$ QLs are described by the four-band model in the basis
$(P1^{+}_z\!\uparrow,P2^{-}_z\!\uparrow,P1^{+}_z\!\downarrow,P2^{-}_z\!\downarrow)$\cite{Zhang2009, Liu2010, Mohanta_SciRep2017, Singh2024}.
The intra-QL block is
\begin{equation}
H_0(\mathbf{k}_{\parallel}) =
\begin{pmatrix}
\epsilon_{\mathrm{TI}} + M & 0 & 0 & A_0 k_- \\
0 & \epsilon_{\mathrm{TI}} - M & A_0 k_- & 0 \\
0 & A_0 k_+ & \epsilon_{\mathrm{TI}} + M & 0 \\
A_0 k_+ & 0 & 0 & \epsilon_{\mathrm{TI}} - M
\end{pmatrix},
\label{eq:H0_TI}
\end{equation}
and the inter-QL hopping is
\begin{equation}
H_1 =
\begin{pmatrix}
-M_1 - C_1 & i B_0/2 & 0 & 0 \\
i B_0/2 & M_1 - C_1 & 0 & 0 \\
0 & 0 & -M_1 - C_1 & -i B_0/2 \\
0 & 0 & -i B_0/2 & M_1 - C_1
\end{pmatrix}.
\label{eq:H1_TI}
\end{equation}
The momentum-dependent functions are
\begin{align}
\epsilon_{\mathrm{TI}}(\mathbf{k}_{\parallel}) &= C_0 + 2C_1 + 2C_2\big[\,2 - \cos(k_x a) - \cos(k_y a)\,\big], \\
M(\mathbf{k}_{\parallel}) &= M_0 + 2M_1 + 2M_2\big[\,2 - \cos(k_x a) - \cos(k_y a)\,\big], \\
k_\pm &= \sin(k_x a) \pm i \sin(k_y a),
\end{align}
with lattice constant $a$. The parameters are $A_0=0.8$~eV, $B_0=0.32$~eV, $C_0=-0.0083$~eV, $C_1=0.024$~eV, $C_2=1.77$~eV, $M_0=-0.28$~eV, $M_1=0.216$~eV, $M_2=2.6$~eV, and $a=4.14$~\AA. The in-plane momenta in $H_0,H_1$ are written in the Bi$_2$Se$_3$ convention (lattice constant $a$), whereas those in the RuO$_2$ blocks of Appendix~\ref{appendix:slab_model} are dimensionless. The two are matched at the shared interfacial $\mathbf{k}_{\parallel}$ in the slab approximation. This approximation is valid because the calculations are done close to the $\Gamma$ point.

\section{Planar Berry curvature}
\label{appendix:berry}

The planar Hall response requires finite in-plane components of the Berry curvature. In a two-dimensional band model $\Omega_x,\Omega_y$ vanish and only $\Omega_z$ remains finite. The slab model gives finite $\Omega_x,\Omega_y$ due to its layered structure. We calculate them using the out-of-plane position-operator method of Ghorai~\textit{et al.}~\cite{Ghorai2025}, in which the role of $\partial H/\partial k_z$ is taken by the layer position operator $\hat{Z}=\mathrm{diag}(z_\mu)$, where $z_\mu$ is the out-of-plane position of basis state $\ket{\mu}$. The orbital magnetic moment is also computed by the same method. For a non-degenerate band $n$,
\begin{align}
  \Omega^{n}_{x}(\mathbf{k}) &= +2\,\mathrm{Re}
    \sum_{m\neq n}
    \frac{\langle n|\partial_{k_y}H|m\rangle\,\langle m|\hat{Z}|n\rangle}{E_n - E_m},
    \label{eq:Omx}\\[2pt]
  \Omega^{n}_{y}(\mathbf{k}) &= -2\,\mathrm{Re}
    \sum_{m\neq n}
    \frac{\langle n|\partial_{k_x}H|m\rangle\,\langle m|\hat{Z}|n\rangle}{E_n - E_m},
    \label{eq:Omy}\\[2pt]
  \Omega^{n}_{z}(\mathbf{k}) &= -2\,\mathrm{Im}
    \sum_{m\neq n}
    \frac{\langle n|\partial_{k_x}H|m\rangle\langle m|\partial_{k_y}H|n\rangle}
         {(E_n - E_m)^2}.
    \label{eq:Omz}
\end{align}

\section{Minimal model to understand planar Hall response at TI/AM interface}
\label{app:minimal}

The minimal model for the TI/AM interface, with $\hbar=1$ and
$\bm k=k(\cos\phi,\sin\phi)$, can be written as
\begin{equation}
\begin{split}
H(\bm k)={}&Dk^{2}
+v\big(k_x\sigma_y-k_y\sigma_x\big)
+\big(J_0+\beta\,k_xk_y\big)\,\hat{\bm n}\!\cdot\!\bm\sigma\\
&+\gamma\,k_xk_y
+\bm B\!\cdot\!\bm\sigma .
\end{split}
\label{app:eq:H}
\end{equation}

The first two terms describe the surface states of the topological insulator. Here, $v$ is the Dirac velocity and $D$ quantifies the particle--hole asymmetry. The exchange coupling to the altermagnet along the N\'eel direction $\hat{\bm n}=\mathbf{J}/|\mathbf{J}|$ contains two contributions. The first is an isotropic term $J_0$ and the second is a $d$-wave term $\beta k_xk_y$. The latter represents the bulk-like altermagnetic splitting. The term $\gamma k_xk_y$ is its spin-independent $B_{2g}$ counterpart. The last term is the Zeeman term, where $\bm B$ denotes the Zeeman energy $(g_{\mathrm{TI}}\mu_B/2)\bm B_{\mathrm{ext}}$.

The form of Eq.~\eqref{app:eq:H} is fixed by symmetry. $J_0$, $\beta k_xk_y$, and $\gamma k_xk_y$ are the lowest-order isotropic exchange and $B_{2g}$ terms in $k$ allowed at the interface, and we treat them as effective couplings. The coupling $\beta\propto t_6J$ inherits the bulk $B_{2g}$ splitting and is present for any tunneling strength. In contrast, $J_0$ and $\gamma$ are not additional model parameters but a consequence of the interface, at which the two Ru sublattices are inequivalent. They therefore remain finite for any ratio of the sublattice tunneling amplitudes, including equal tunneling. Only $\beta$ and $\gamma$ have the crystal-fixed angular dependence $k_xk_y=\tfrac{k^2}{2}\sin2\phi$. These terms therefore play the role of the bond order.

As a result, Eq.~\eqref{eq:parity_main} takes the form
\begin{equation}
\sigma_{xy}(\xi+\pi/2;\beta,\gamma)
=
-\sigma_{xy}(\xi;-\beta,-\gamma).
\end{equation}

The three couplings affect the TI surface states in different ways. While $J_0$ produces an isotropic exchange term, $\beta$ introduces a momentum-dependent spin splitting, and $\gamma$ leads to a spin-independent anisotropic deformation. Together, they reshape the Fermi contour and the corresponding electronic velocities, which provides the microscopic origin of the planar Hall effect. We first examine this mechanism for a N\'eel vector rotating within the plane.

\subsection{N\'eel-vector rotation and zero-field planar Hall response}
\label{app:bands}

We first consider an in-plane N\'eel vector $\hat{\bm n}=(\cos\alpha_N,\sin\alpha_N,0)$ and set $\bm B=0$. Projecting the spin onto the N\'eel axis, $\sigma_\parallel=\hat{\bm n}\!\cdot\!\bm\sigma$ and $\sigma_\perp=(\hat{\bm z}\times\hat{\bm n})\!\cdot\!\bm\sigma$, the Hamiltonian in Eq.~\eqref{app:eq:H} becomes
\begin{equation}
\begin{split}
H={}&Dk^2+\frac{\gamma k^2}{2}\sin2\phi
+\big[\Delta(k,\phi)-vk\sin(\phi-\alpha_N)\big]\sigma_\parallel\\
&+vk\cos(\phi-\alpha_N)\sigma_\perp,
\end{split}
\end{equation}
where
\begin{equation}
\Delta(k,\phi)=J_0+\frac{\beta k^2}{2}\sin2\phi.
\end{equation}

The eigenvalues of Eq.~\eqref{app:eq:H} at $\bm B=0$ are
\begin{equation}
\begin{split}
\varepsilon_\pm={}&Dk^2+\frac{\gamma k^2}{2}\sin2\phi\\
&\pm\sqrt{
\big[\Delta-vk\sin(\phi-\alpha_N)\big]^2
+(vk)^2\cos^2(\phi-\alpha_N)}.
\end{split}
\label{app:eq:bands}
\end{equation}

Expanding for $\Delta\ll vk$ gives
\begin{equation}
\begin{split}
\varepsilon_\pm&={}Dk^2+\frac{\gamma k^2}{2}\sin2\phi\\
&\pm\left[
vk-\Delta\sin(\phi-\alpha_N)
+\frac{\Delta^2\cos^2(\phi-\alpha_N)}{2vk}
+O(\Delta^3)
\right].
\end{split}
\end{equation}

To first order in the couplings, the upper band can be written as an isotropic part with a weak anisotropic deformation,
\begin{equation}
\begin{split}
\varepsilon_+&=Dk^2+vk+\delta\varepsilon,\\
\delta\varepsilon&\simeq
\frac{\gamma k^2}{2}\sin2\phi
-J_0\sin(\phi-\alpha_N)\\
&\quad-\frac{\beta k^2}{2}\sin2\phi\,
\sin(\phi-\alpha_N).
\end{split}
\label{app:eq:de}
\end{equation}

\begin{figure*}[t]
\centering
\includegraphics[width=168mm]{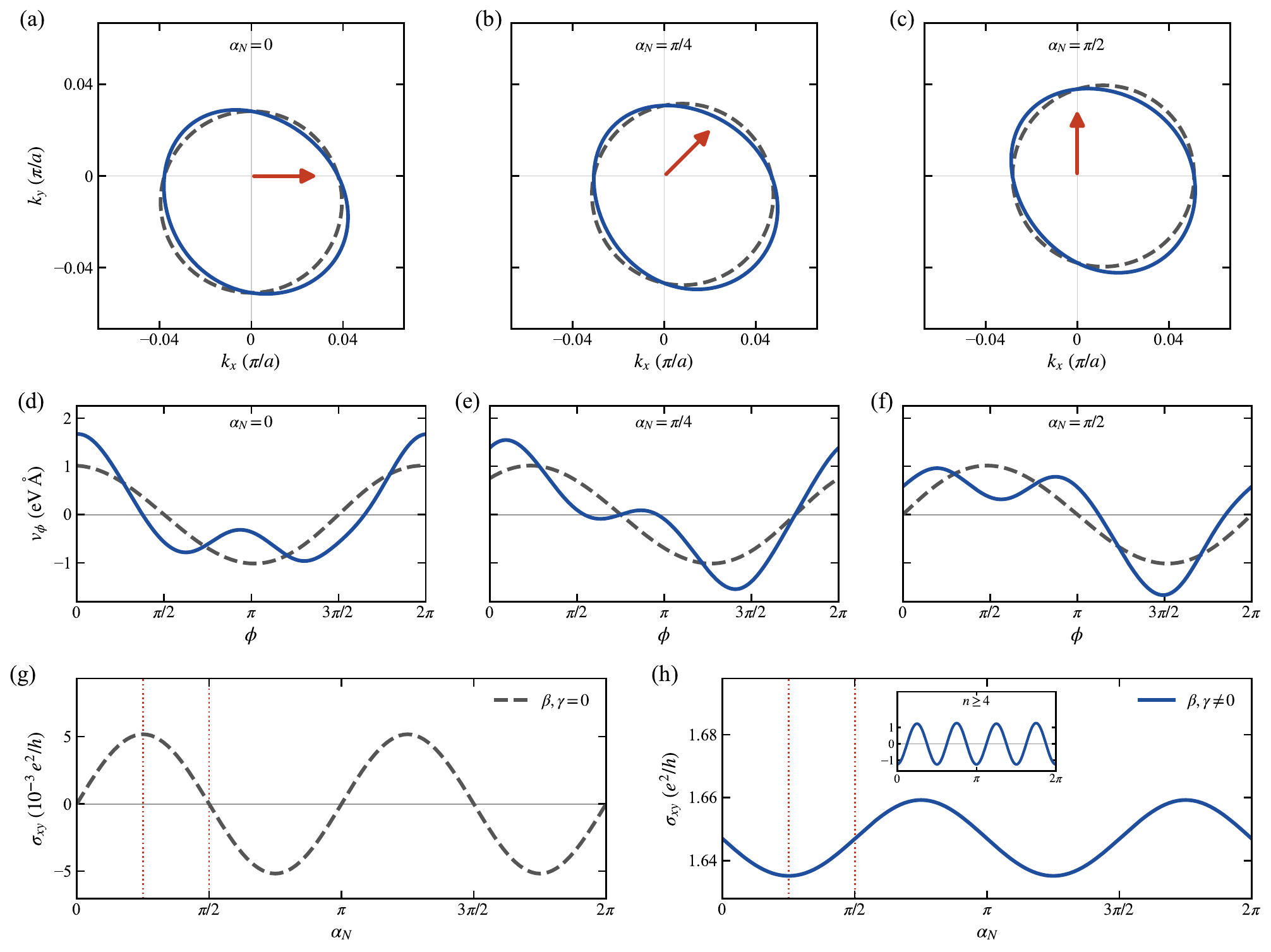}
\caption{Fermi-contour deformation and planar Hall response of the minimal model,
Eq.~\eqref{app:eq:bands}. (a)--(c) Fermi contour of the $\varepsilon_+$ band for N\'eel angles
$\alpha_N=0$, $\pi/4$ and $\pi/2$, with $\hat{\bm n}$ represented by red arrows. (d)--(f) Tangential velocity
$v_\phi$ along the corresponding contours. In (a)--(f), solid (blue) curves: $\beta,\gamma\neq0$; dashed (grey)
curves: $\beta=\gamma=0$. (g), (h) Planar Hall conductivity $\sigma_{xy}$, obtained by integrating
$v_xv_y$ over the Fermi contour, as a function of $\alpha_N$ for (g) $\beta=\gamma=0$ and
(h) $\beta,\gamma\neq0$. The red dotted lines mark $\alpha_N=\pi/4$ and $\pi/2$. Inset of (h) plots
the $n\geq4$ harmonic content of $\sigma_{xy}(\alpha_N)$ in units of $10^{-4}\,e^2/h$.}
\label{app:fig:fermi}
\end{figure*}

The resulting Fermi contour becomes anisotropic. The isotropic exchange term $J_0$ shifts the contour, whereas the $d$-wave contributions induce a diagonal distortion along the crystal directions $x=\pm y$. This deformation is N\'eel angle dependent as shown in Fig.~\ref{app:fig:fermi}(a)--(c). We then analyze the velocity components to understand the effect of this Fermi-contour deformation on the planar Hall response.

At $\bm B=0$, the velocity product $v_xv_y$ weighted over the Fermi contour is the only term that contributes to transverse conductivity. Therefore, we resolve the velocity into radial and tangential components,

\begin{equation}
v_x=v_k\cos\phi-v_\phi\sin\phi,\qquad
v_y=v_k\sin\phi+v_\phi\cos\phi,
\label{app:eq:vpolar}
\end{equation}
where
\[
v_k=\partial_k\varepsilon_+,\qquad
v_\phi=k^{-1}\partial_\phi\varepsilon_+.
\]

This gives
\begin{equation}
v_xv_y=
\frac{1}{2}(v_k^2-v_\phi^2)\sin2\phi
+v_kv_\phi\cos2\phi.
\label{app:eq:vxvy}
\end{equation}

From Eq.~\eqref{app:eq:de}, the radial velocity is isotropic to leading order, $v_k\simeq v+2Dk$, whereas the tangential velocity arises from the angular dependence of the dispersion:
\begin{equation}
\begin{split}
v_\phi
&=\gamma k\cos2\phi
-\frac{J_0}{k}\cos(\phi-\alpha_N)\\
&\quad-\frac{\beta k}{2}
\big[2\cos2\phi\sin(\phi-\alpha_N)
+\sin2\phi\cos(\phi-\alpha_N)\big].
\end{split}
\label{app:eq:vphi}
\end{equation}

When $J_0=\beta=\gamma=0$, the tangential component of velocity vanishes $v_\phi=0$ and the velocity product reduces to $\tfrac12v_k^2\sin2\phi$. The transverse conductivity is zero in this case. In contrast, finite $v_{\phi}$ leads to a nonzero transverse conductivity. Therefore, at leading order, the anisotropic couplings $\beta$, $\gamma$, and $J_0$ produce the zero-field planar Hall response by altering the electronic velocities and the shape of the Fermi contour, as shown in Fig.~\ref{app:fig:fermi}(d)--(h).

\subsection{Angular harmonics under N\'eel-vector rotation}
\label{app:harmonics}

The Fermi-surface deformation explains the origin of the zero-field planar Hall response. However, the angular dependence of the conductivity is governed by the competition between the rotating N\'eel vector and the anisotropy fixed to the crystal axes. We now use this distinction to establish the allowed angular harmonics of $\sigma_{xy}$.
Measuring the momentum angle relative to $\hat{\bm n}$ by defining $\phi'=\phi-\alpha_N$ removes $\alpha_N$ from the rotating terms. However, the crystal-fixed terms still depend on $\alpha_N$ through, $\sin2\phi=\sin2(\phi'+\alpha_N).$
Expanding it gives factors of $e^{\pm2i\alpha_N}$. Thus, each power of the crystal-fixed couplings $\beta$ and $\gamma$ can introduce additional angular phases. The final rotation of the conductivity tensor back to the crystal frame introduces another factor of $e^{\pm2i\alpha_N}$. Since multiplication of these exponential factors adds their angular indices, their combination determines the allowed harmonics of the conductivity. Specifically, a contribution of order $q$ in $(\beta,\gamma)$ contains up to $q$ additional factors of $e^{\pm2i\alpha_N}$ from
the crystal-fixed terms. Combining these with the tensor rotation factor gives harmonics of the form
\[
n=|2+2L|,
\]
where $|L|\leq q$ and $L\equiv q\,(\mathrm{mod}\,2)$. Thus, even orders contribute harmonics with $n\equiv2\,(\mathrm{mod}\,4)$, while odd orders contribute harmonics with $n\equiv0\,(\mathrm{mod}\,4)$.

Consider a special case $J_0=\gamma=0$. The Hamiltonian then depends on $\beta$ and $\hat{\bm n}$ only through their product $\beta\hat{\bm n}$. Reversing the sign of $\beta$ is therefore equivalent to rotating the N\'eel vector by $\pi$, or $\alpha_N\rightarrow\alpha_N+\pi$. Since the system is invariant under $C_{2z}$, $\sigma_{xy}$ remains unchanged. Consequently, the conductivity must be an even function of $\beta$, and all odd-order contributions in $\beta$ vanish. A pure $d$-wave splitting therefore produces only the harmonics $n=2,6,10,\ldots$. The angle-independent offset and the $n=4$ harmonic can appear only when $J_0$ or $\gamma$ is nonzero. These terms originate from the interface.

\begin{figure}[t]
\begin{center}
\vspace{-0mm}
\epsfig{file=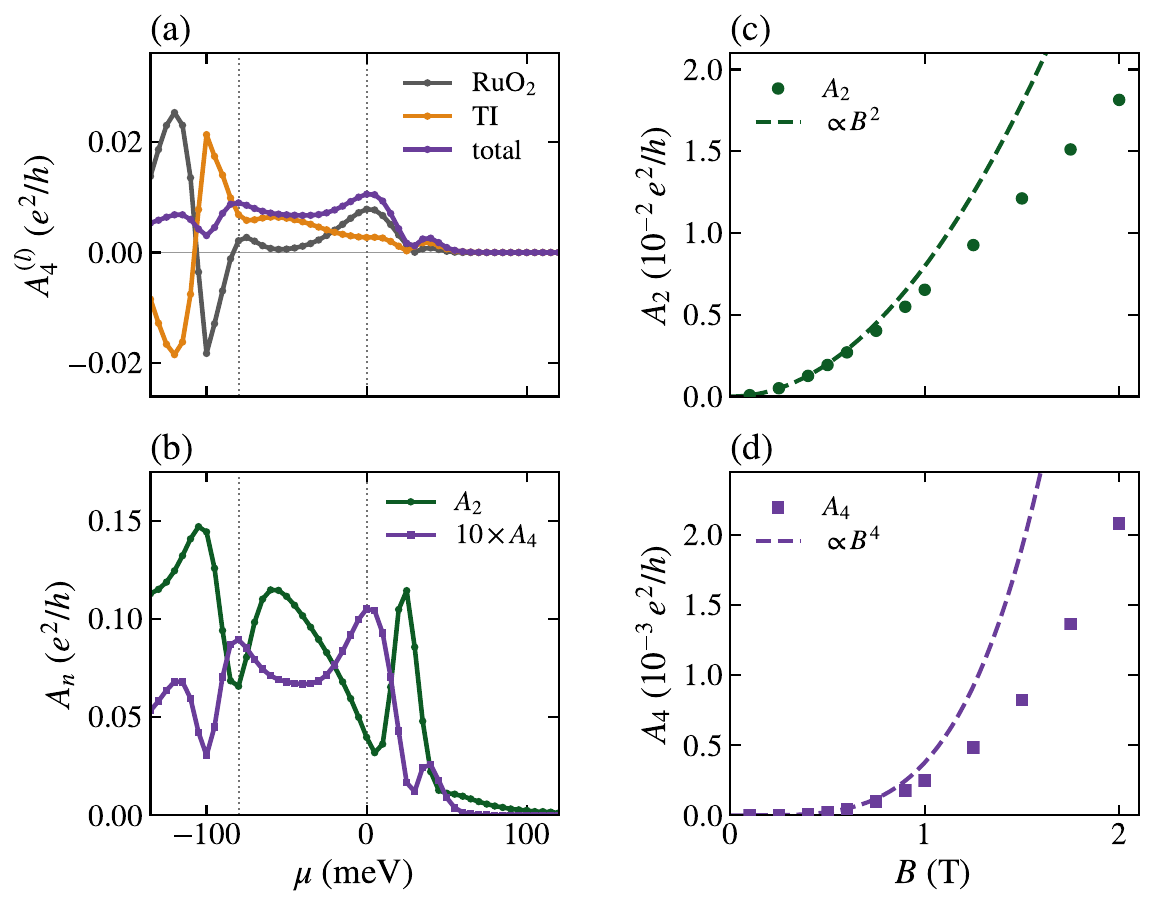,trim=0.2in 0.2in 0.2in 0.2in,clip=false, width=86mm}
\caption{Chemical-potential and field dependence of the planar Hall harmonics of the TI/AM slab. (a)~For in-plane N\'eel rotation at $B=0$, the net contributions from the RuO$_2$ layers and the TI quintuple layers to $A_4$, and the total contribution. (b)~$A_2$ and $10\times A_4$ variation with $\mu$, for the same rotation. The dotted lines mark $\mu=-0.08$~eV, used in the main text, and $\mu=0$, where $A_4$ is largest. (c)~$A_2$ and (d)~$A_4$ dependence on the field with $\mathbf J\parallel\hat z$ at $\mu=-0.08$~eV. Dashed curves are $B^2$ and $B^4$ fits to the data. All other parameters are the same as in Fig.~\ref{fig3}.}
\label{app:fig:mu_B}
\vspace{-4mm}
\end{center}
\end{figure}

Figure~\ref{app:fig:mu_B}(a) resolves $A_4$ into the contributions from the TI and RuO$_2$ layers. The layer dependent contribution is obtained by weighting each state at the Fermi level with its spectral weight in each layer. For a RuO$_2$ slab, the two  surfaces give equal and opposite contributions to $A_4$, canceling the overall effect. Coupling to the TI on one side makes the two surfaces inequivalent, resulting in a finite $A_4$. Figure~\ref{app:fig:mu_B}(b) shows that $A_4$ remains finite for a range of $\mu$, only if RuO$_2$-derived states are present at the Fermi level. The interface therefore plays the central role, as it converts the compensated bond-order anisotropy of RuO$_2$ into a net fourth harmonic. For TI/AFM, $A_4$ vanishes at every $\mu$.

\subsection{In-plane magnetic-field rotation}
\label{app:field}

We now consider the case $\hat{\bm n}\parallel\hat{ z}$ and an in-plane magnetic field $\bm B$. At zero field, the energy bands are
\begin{equation}
\varepsilon_\pm=Dk^2+\gamma k_xk_y
\pm\sqrt{v^2k^2+\mathcal{M}(\bm k)^2},
\end{equation}
where $\mathcal{M}(\bm k)=J_0+\beta k_xk_y$ is the momentum-dependent exchange mass.
For $\mathcal{M}\ll vk$, expanding the upper band gives
\begin{equation}
\varepsilon_+\simeq Dk^2+vk+\frac{J_0^2}{2vk}
+\left(\gamma+\frac{J_0\beta}{vk}\right)k_xk_y.
\end{equation}

The last term produces a $B_{2g}$ deformation of the Fermi line. Thus, even for an out-of-plane N\'eel vector, the crystal-fixed anisotropy produces a deformation of the zero-field Fermi contour. As in the in-plane N\'eel configuration, a finite zero-field offset requires a nonzero $\gamma$ or a finite $J_0\beta$ contribution. These terms originate from the interface.
An in-plane magnetic field introduces additional contributions through the displacement of the Dirac cone. To examine this effect, we rewrite the Dirac and Zeeman terms as
$v(k_x\sigma_y-k_y\sigma_x)+\bm B\cdot\bm\sigma = v\left[\left(k_x+\frac{B_y}{v}\right)\sigma_y -\left(k_y-\frac{B_x}{v}\right)\sigma_x\right].$
The magnetic field therefore shifts the centre of the Dirac cone to $\bm k_B=\left(-B_y/v, B_x/v\right).$ For $B_{\mathrm{ext}}=5$~T, $|\bm k_B|\approx9\times10^{-4}$~\AA$^{-1}$, which is much smaller than $k_F\approx0.024$~\AA$^{-1}$ at $\mu=-0.08$~eV. Therefore, in the minimal model we use the expansion to the order of $B^2$.

Introducing the shifted momentum $\bm k=\bm k_B+\bm\kappa$, where $\bm\kappa$ is measured relative to the new Dirac-cone centre, the Dirac term retains its original form $H_D=v(\bm\kappa\times\bm\sigma)_z$. Expanding the spin-independent terms around the shifted momentum,
\begin{align*}
D k^2 + \gamma k_xk_y = D k_B^2 +\gamma k_{Bx} k_{By}
+ D \kappa^2 + \gamma \kappa_x \kappa_y +\bm w \cdot \bm\kappa,
\end{align*}
where $\bm w=\left(2Dk_{Bx}+\gamma k_{By},\,2Dk_{By}+\gamma k_{Bx}\right)$. The term $\bm w\cdot\bm\kappa$ is linear in the shifted momentum and describes a tilt of the displaced Dirac cone. It originates from the particle--hole asymmetry term $Dk^2$ and the spin-independent anisotropic term $\gamma k_xk_y$.

For a weakly tilted cone, the leading off-diagonal conductivity is quadratic in the tilt components. Within the Boltzmann transport treatment, it takes the form
\[
\delta\sigma_{xy}=K w_xw_y,
\]
where \(K\) is a coefficient determined by the transport integral and depends on the electronic parameters, including the chemical potential \(\mu\), Dirac velocity \(v\), and relaxation time \(\tau_{\mathrm{r}}\)~\cite{Zheng2020}. Using the expression for \(\bm w\), we obtain
\[
w_xw_y=(4D^2+\gamma^2)k_{Bx}k_{By}
+2D\gamma(k_{Bx}^2+k_{By}^2).
\]
For an in-plane magnetic field $\bm B=B(\cos\varphi_B,\sin\varphi_B),$ the shifted momentum satisfies
\[
k_{Bx}k_{By}
=-\frac{B^2}{2v^2}\sin2\varphi_B,
\qquad
k_{Bx}^2+k_{By}^2=\frac{B^2}{v^2}.
\]
Consequently, the tilt-induced contribution to the transverse conductivity becomes
\begin{equation}
\delta\sigma_{xy}
=-K\frac{(4D^2+\gamma^2)B^2}{2v^2}
\sin2\varphi_B
+K\frac{2D\gamma B^2}{v^2}.
\label{app:eq:tilt}
\end{equation}

The two terms in Eq.~\eqref{app:eq:tilt} have distinct physical origins. The first term describes the conventional twofold planar Hall response of a TI surface. It is the only contribution in the antiferromagnetic limit \(\beta=\gamma=0\). The second term is independent of the field angle and gives an additional field-induced offset proportional to \(D\gamma B^2\). It originates from the bond-dependent contribution to the cone tilt and requires both particle-hole asymmetry and spin-independent anisotropy.

In addition to shift and tilt in the Dirac cone, the magnetic field also modifies the momentum-dependent exchange mass. For \(\hat{\bm n}=\hat{\bm z}\), the mass is $\mathcal{M}(\bm k)=J_0+\beta k_xk_y$. Considering the momentum-independent contribution at the shifted cone centre gives
\[
\mathcal{M}(\bm k_B)=J_0+\beta k_{Bx}k_{By}
=J_0-\frac{\beta B^2}{2v^2}\sin2\varphi_B.
\]
Thus, the field-induced shift also produces an angular dependence in the effective exchange mass. To obtain the corresponding contribution to the conductivity, we treat the field-induced mass correction $\delta\mathcal{M}_B=-(\beta B^2\sin2\varphi_B)/2v^2$
as a perturbation to the zero-field exchange mass \(J_0\). Expanding the zero-field conductivity to first order in \(\delta\mathcal{M}_B\), we obtain
\[
\delta\sigma_{xy}^{(M)}
\simeq
\frac{\partial\sigma_{xy}^{(0)}}{\partial J_0}\delta\mathcal{M}_B
=
-\frac{\beta B^2}{2v^2}
\frac{\partial\sigma_{xy}^{(0)}}{\partial J_0}
\sin2\varphi_B.
\]
This contribution originates from the momentum-dependent exchange coupling and provides an additional twofold component to the planar Hall response. Depending on the sign of \(\beta\,\partial\sigma_{xy}^{(0)}/\partial J_0\), it can either enhance or suppress the tilt-induced contribution.

The angular harmonics under field rotation follow the same phase-counting principle discussed for N\'eel-vector rotation. Here, the field angle $\varphi_B$ replaces the N\'eel angle $\alpha_N$. Each in-plane Zeeman-field factor carries a phase $e^{\pm i\varphi_B}$, while the crystal-fixed terms retain their angular dependence relative to the crystal axes. Their combination determines the allowed harmonics according to Eq.~\eqref{eq:parity_main}. In particular, the cone-tilt contribution above produces a twofold term and an angle-independent offset at order $B^2$. Fig.~\ref{app:fig:mu_B}(c)-(d) shows the dependence of $A_2$ and $A_4$ on the field. The second and fourth harmonics follow a $B^2$ and $B^4$ dependence on the field, respectively, for lower field values. A deviation from this behaviour can be seen at field values higher than 1 T.

\bibliography{ref}

\end{document}